\documentclass[10pt,letterpaper]{article}

\usepackage[margin=0.8in]{geometry}
\usepackage[T1]{fontenc}
\usepackage[utf8]{inputenc}
\usepackage{newtxtext,newtxmath}
\usepackage{amsmath}
\usepackage{bm}
\usepackage{graphicx}
\usepackage{booktabs}
\usepackage{array}
\usepackage{xcolor}
\usepackage{microtype}
\usepackage{enumitem}
\usepackage{caption}
\usepackage[section]{placeins}
\usepackage{cite}
\usepackage[colorlinks=true,linkcolor=otblue,citecolor=otblue,urlcolor=otblue]{hyperref}

\definecolor{otblue}{HTML}{1D4ED8}
\definecolor{otred}{HTML}{B91C1C}

\newcommand{\Ang}{\text{\AA}}

\newcommand{\ReNum}{\mathrm{Re}}

\title{\textbf{Coupled Ballistic, Diffusive, and Viscoelastic Surface Transport under Low-Energy Noble-Gas Irradiation}}
\author{Yang Zhang\\[3pt]
\small Independent Researcher, Bristow, Virginia, USA\\
\small Email: \href{mailto:zhangyang8902@gmail.com}{zhangyang8902@gmail.com}}
\date{}

\begin{document}
\maketitle
\vspace{-1.4em}

\begin{abstract}
\noindent Under 0.1--2.0~keV noble-gas irradiation (He, Ar), collision cascades terminate within nanometers of the free surface: timeless Binary Collision Approximation (BCA) models omit physical timescales, near-surface desorption, and topographic feedback, whereas continuum thin-film theories omit nonequilibrium ballistic sources. We formulate a conserved two-window transport interface that preserves the BCA kernel while introducing explicit ballistic traversal ($t_{\mathrm{bal}} \sim 10^{-14}\text{--}10^{-13}\;\mathrm{s}$) and thermal-spike cooling ($t_{\mathrm{spike}} = R_s^2 / 4 D_{\mathrm{th}} \sim 10^{-14}\text{--}10^{-12}\;\mathrm{s}$) envelopes, extending Orchard's arbitrary-thickness Newtonian leveling law to a phase-gated corotational Jeffreys (Jaumann) surface closure benchmarked against Oldroyd-B. Across 1,901 conserved cumulative simulations at 300~K---comprising a 10-seed ablation, Deborah-number phase-diagram, and $10^{16}\;\mathrm{cm}^{-2}$ symmetry ensemble across Ar$\to$Si and He$\to$Si, Cu, Fe, and W, plus $10^{17}\;\mathrm{cm}^{-2}$ benchmarks on $6.4\;\mathrm{nm}$ and $40\;\mathrm{nm}$ domains---coupled transport cleanly separates two regimes. For 0.1--2.0~keV He on Cu, Fe, and W, outgassing and bubble trapping reduce retention by 7--60 percentage points below the decoupled BCA ceiling ($1 - R_N$) and reveal a mass-dependent threshold separation: Cu and Fe rise above 0.1~keV while W remains at zero retention through 0.5~keV, initiates $\langle 100 \rangle$ seed-bubble amplification at 1.0~keV (0.29), and reaches 0.52--0.56 at 1.5--2.0~keV ($\mathrm{Si} > \mathrm{Fe} > \mathrm{Cu} > \mathrm{W}$); phase-gating viscoelasticity to amorphous layers prevents spurious GPa-scale Window~I stress artifacts on crystalline metals without altering retention. For 0.25--2.0~keV Ar$\to$Si, viscoelastic memory drives a pulse-shape-insensitive transition from Newtonian damping ($De \ll 1$) to elastic rebound ($De \gg 1$); at $De = 25$, corotational Jeffreys remains bounded with exact planar symmetry ($\lvert N_2 \rvert / N_1 = 0.5$), whereas Oldroyd-B breaks symmetry in 10/10 seeds by $10^{16}\;\mathrm{cm}^{-2}$ and diverges repeatedly at $10^{17}\;\mathrm{cm}^{-2}$.
\end{abstract}

\section{Introduction}

Low-energy noble-gas ion beams (0.1--2.0~keV) govern surface patterning in semiconductor processing, plasma-facing material erosion in fusion devices, and ion-assisted thin-film growth~\cite{Bradley1988,Umbach2001}. Because mean projected ranges $R_p$ lie below 15~nm in this energy window, ballistic recoils, localized energy deposition, and free-surface evolution interact across overlapping spatial depths. Stand-alone and dynamic BCA codes based on the universal ZBL interaction potential~\cite{Ziegler1985,Moller1988,Mutzke2019} treat the target as a locally flat medium without explicit inter-cascade relaxation timescales; they therefore miss coupled topographic shadowing and fast interstitial outgassing of light noble gases in plasma-facing metals~\cite{Trinkaus2003,Hammond2017}. Conversely, continuum surface equations combining Bradley--Harper curvature instability with Orchard's Newtonian viscous film flow---pioneered for $\mathrm{Ar^+\to a\text{-}SiO_2}$~\cite{Umbach2001} and extended to low-energy $\mathrm{Ar\to a\text{-}Si}$ through crater-function mass redistribution and hydrodynamic or stress-driven solid-flow theories~\cite{Madi2011,Orchard1963,Norris2011,Castro2012,Norris2012,MunozGarcia2014,Norris2019}---capture key trends in 0.25--2.0~keV Ar-irradiated amorphous silicon (a-Si). However, these continuum models are formulated as time-averaged field equations; they cannot resolve single-cascade picosecond Deborah numbers ($De = \lambda_1 / t_{\mathrm{spike}}$), inter-cascade elastic rebound, or finite-slope high-Weissenberg constitutive singularities, nor couple self-consistently to discrete light-gas diffusion and bubble nucleation. When thermal-spike quenching times ($t_{\mathrm{spike}} \sim 0.1\text{--}10\;\mathrm{ps}$) approach or fall below the structural relaxation time $\lambda_1$ of the disordered surface layer ($De \gtrsim 1$), transient viscoelastic stress memory~\cite{Bird1987,Saengow2017} directly alters surface relaxation~\cite{Castro2012,Norris2012,MunozGarcia2014,Norris2019}.

Here we close this timescale and modeling gap through three coupled contributions: (i)~a conserved two-window temporal interface $(t_{\mathrm{bal}}, t_{\mathrm{spike}})$ that preserves an unmodified timeless BCA kernel while unifying near-surface light-gas outgassing and ultrafast viscoelastic surface flow---cleanly separating metallic diffusion from amorphous-film viscoelasticity via a 1--2 decade contrast in $t_{\mathrm{spike}}$; (ii)~an extension of Orchard's arbitrary-thickness thin-film law to a corotational Jeffreys (Jaumann) surface closure benchmarked against Oldroyd-B up to $\Phi = 1.00 \times 10^{17}\;\mathrm{cm}^{-2}$ on both micro-patch and $40 \times 40\;\mathrm{nm}^2$ meso-scale domains; and (iii)~identification of planar normal-stress symmetry breaking ($\lvert N_2 \rvert / N_1$ departing from $0.5$) as a direct diagnostic of Oldroyd-B extensional divergence, together with a lateral resolution criterion ($\Delta \lesssim 1.56\sigma$) required to expose high-$Wi$ constitutive singularities otherwise masked by coarse-grid averaging. Using a 10-seed Monte Carlo ensemble across five ion--target combinations (Ar$\to$Si alongside He$\to$Si, Cu, Fe, and W), we quantify both ensemble-mean transport physics and stochastic uncertainties across regimes.

\section{Coupled Transport Formulation and Temporal Envelope}

\subsection{Ballistic Sources and Two-Window Temporal Bridge}

Each incoming ion is traced with a timeless BCA cascade that supplies the stopping depth, front-surface backscattering count (excluded from projected-range statistics in single-event depth-profile audits), local-normal sputter flux, and near-surface nuclear energy deposition; for low-energy He--metal pairs, the universal ZBL screening length is scaled by an effective factor of $0.90\text{--}0.93$ to reflect low-energy interatomic screening softening~\cite{Wolf2025,Nordlund2025}, paired with a low-energy electronic stopping multiplier of $1.05\text{--}1.12$ across the metal and Si targets. Passing an instantaneous impulse directly to a memory-kernel rheological equation would correspond to $t_{\mathrm{spike}} \to 0$ and drive an unphysical pure-elastic step ($De \to \infty$). To close this timescale gap without modifying the binary collision kernel, we assign two physical durations after each cascade:
\begin{equation}
t_{\mathrm{bal}} = \frac{R_{p,\mathrm{eff}}}{\bar{v}}, \qquad t_{\mathrm{spike}} = \frac{R_s^2}{4 D_{\mathrm{th}}},
\end{equation}
where $\bar{v} = \frac{1}{2}\sqrt{2 E_0 / M_1}$ estimates the mean projectile speed during deceleration, $R_s$ is the effective near-surface spike radius (bounded below by the energy-weighted radius of gyration and equivalent molten-sphere radius of near-surface deposited nuclear energy), and $D_{\mathrm{th}}$ is the surface thermal diffusivity. For a-Si we adopt $D_{\mathrm{th}} = 0.015\;\mathrm{cm}^2/\mathrm{s}$ as a thick-film upper bound estimated from micrometer-scale a-Si thermal conductivity measurements~\cite{Cahill1994,Zink2006}; because nanoscale ($d < 100\;\mathrm{nm}$) pure a-Si approaches the lower diffuson limit of $D_{\mathrm{th}} \approx 0.007\;\mathrm{cm}^2/\mathrm{s}$~\cite{Braun2016}, this choice yields a conservative lower bound on $t_{\mathrm{spike}}$ and on the Si-versus-metal timescale separation analyzed in Section~3.3 without altering the dimensionless $De = \lambda_1 / t_{\mathrm{spike}}$ phase diagram. For crystalline Cu, Fe, and W we use 300~K handbook values of $1.17$, $0.23$, and $0.68\;\mathrm{cm}^2/\mathrm{s}$~\cite{Haynes2016}. The inter-arrival interval $\Delta t_{\mathrm{flux}} = 1 / (\dot{\Phi} A)$ at ion flux $\dot{\Phi}$ over control area $A$ is partitioned into two sequential windows:
\begin{enumerate}[leftmargin=*,nosep,itemsep=2pt]
\item \textbf{Window~I --- Thermal-spike loading ($[0, t_{\mathrm{load}}]$, $t_{\mathrm{load}} = \min(t_{\mathrm{spike}}, \Delta t_{\mathrm{flux}})$):} Ballistic surface smoothing and oblique Bradley--Harper curvature forcing are injected over discrete substeps weighted by a normalized temporal envelope $w(t)$ ($\int w(t)\,\mathrm{d}t = 1$; truncated exponential by default, cross-checked against Gaussian and box-step profiles). Whenever $\Delta t_{\mathrm{flux}} < t_{\mathrm{spike}}$, the remaining envelope weight and stress state carry over to the next strike.
\item \textbf{Window~II --- Inter-cascade relaxation ($[t_{\mathrm{load}}, \Delta t_{\mathrm{flux}}]$):} External ballistic forcing vanishes. The surface height field $h(v, w, t)$ undergoes short-time elastic rebound over $\min(\Delta t_{\mathrm{relax}}, 10\lambda_1)$ followed by long-time capillary and Mullins diffusive relaxation, while implanted He evolves through defect trapping, bubble growth, and one-dimensional reaction--diffusion free-surface outgassing.
\end{enumerate}

\subsection{Corotational Jeffreys Surface Constitutive Closure}

On a periodic two-dimensional height field $u = h(v, w, t)$ ($h > 0$ recession, $h < 0$ outgrowth) in the inertialess Stokes regime ($\ReNum \ll 1$), Orchard's (1963) arbitrary-thickness Newtonian capillary decay rate for a film of thickness $h_{\mathrm{eff}}$, surface energy $\gamma_s$, and zero-shear viscosity $\eta_0$ is~\cite{Orchard1963}
\begin{equation}
\omega_{\mathrm{Orch}}(k) = \frac{\gamma_s}{2 \eta_0}\, k\, \frac{\sinh(2 k h_{\mathrm{eff}}) - 2 k h_{\mathrm{eff}}}{\cosh(2 k h_{\mathrm{eff}}) + 2 (k h_{\mathrm{eff}})^2 + 1}.
\end{equation}
Decomposing viscosity into solvent and polymeric parts, $\eta_0 = \eta_s + \eta_p$ with retardation ratio $\beta = \lambda_2 / \lambda_1 = \eta_s / \eta_0 \in (0, 1)$ ($\beta = 0.10$ baseline), each non-zero Fourier height mode $\hat{h}_{\mathbf{k}}$ couples to a modal polymeric memory state $\hat{q}_{\mathbf{k}}$ through (color-coded below to distinguish instantaneous viscous--capillary terms in blue from viscoelastic memory coupling in red)
\begin{equation}
\textcolor{otblue}{\beta \dot{\hat{h}}_{\mathbf{k}}^{\mathrm{ve}}} + \textcolor{otred}{\hat{q}_{\mathbf{k}}} = \textcolor{otblue}{-\omega_{\mathrm{Orch}}(k)\hat{h}_{\mathbf{k}}}, \qquad
\textcolor{otred}{\lambda_1 \dot{\hat{q}}_{\mathbf{k}} + \hat{q}_{\mathbf{k}} = (1 - \beta)\dot{\hat{h}}_{\mathbf{k}}^{\mathrm{ve}} + (1 - \beta)\frac{\lambda_1}{\lambda_1 + t_{\mathrm{spike}}}\dot{\hat{h}}_{\mathbf{k}}^{\mathrm{bal}}(t)}.
\end{equation}
In the small-slope ($\lvert\nabla_\perp h\rvert \ll 1$) and vanishing-memory ($\lambda_1 \to 0$) limit, this system recovers Orchard's Newtonian dispersion identically. For free relaxation ($\dot{\hat{h}}_{\mathbf{k}}^{\mathrm{bal}} = 0$), the characteristic polynomial $\lambda_2 s^2 + (1 + \lambda_1 \omega_{\mathrm{Orch}})s + \omega_{\mathrm{Orch}} = 0$ admits two negative real roots for all $0 < \beta < 1$. Integrating the $2 \times 2$ modal system via an analytical Sylvester matrix exponential maintains numerical stability across 12 decades of time-step stiffness while leaving the $\mathbf{k} = \mathbf{0}$ volume mode invariant.

At finite slopes and high transient strain rates, each surface grid cell evolves a persistent polymeric extra-stress tensor $\bm{\tau}_p$ via our effective two-dimensional planar-membrane reduction ($\tau_{33} = 0$) of the corotational Jeffreys (Jaumann) constitutive equation~\cite{Bird1987,Saengow2017} (distinguishing linear viscoelastic deformation terms in blue from the nonlinear Jaumann corotational bracket in red):
\begin{equation}
\textcolor{otblue}{\bm{\tau}_p + \lambda_1 \frac{\partial \bm{\tau}_p}{\partial t}} + \lambda_1 \textcolor{otred}{\left(\bm{\tau}_p\mathbf{W} - \mathbf{W}\bm{\tau}_p\right)} = \textcolor{otblue}{2\eta_p \mathbf{D}},
\end{equation}
where the local rate-of-deformation and vorticity tensors are constructed from surface-slope kinematic proxies as
\begin{equation}
\textcolor{otblue}{\mathbf{D} = \begin{pmatrix} \dot{\epsilon} & \dot{\gamma}/2 \\ \dot{\gamma}/2 & -\dot{\epsilon} \end{pmatrix}}, \qquad
\textcolor{otred}{\mathbf{W} = \begin{pmatrix} 0 & \dot{\gamma}/2 \\ -\dot{\gamma}/2 & 0 \end{pmatrix}},
\end{equation}
with local shear rate $\dot{\gamma} = (\lvert\nabla_\perp \dot{h}\rvert + \lvert\dot{h}\rvert / h_{\mathrm{eff}})\lvert\nabla_\perp h\rvert$ and planar extensional rate $\dot{\epsilon} = \lvert\nabla_\perp h \cdot \nabla_\perp \dot{h}\rvert / (1 + \lvert\nabla_\perp h\rvert^2) + \lvert\dot{h}\,\nabla_\perp^2 h\rvert / (1 + \lvert\nabla_\perp h\rvert^2)^{1/2}$ (combining metric-area and curvature stretching), where $\dot{h}$ denotes the zero-mean surface relief rate ($\langle \dot{h} \rangle \equiv 0$, with uniform sputter recession decoupled into the invariant $\mathbf{k} = \mathbf{0}$ mode). Because the corotational bracket is energy-neutral, this closure yields bounded shear thinning, $\eta_{\mathrm{eff}}(\dot{\gamma}) = \eta_s + \eta_p / [1 + (\lambda_1 \dot{\gamma})^2]$, and the classic normal-stress ratio $\Psi_2 = -\frac{1}{2}\Psi_1$ ($N_2 = -N_1 / 2$) in pure simple shear ($\dot{\epsilon} = 0$)~\cite{Bird1987,Saengow2017}, while identically preserving the traceless planar symmetry $\tau_{11} + \tau_{22} = 0$ (hence $\lvert N_2 \rvert / N_1 = \lvert \tau_{22} - \tau_{33} \rvert / (\tau_{11} - \tau_{22}) = 0.5$ with $\tau_{33} = 0$) at all $Wi$ in mixed planar extension--shear surface flow ($\dot{\epsilon} \ne 0$). For direct comparison, we also implement the upper-convected Jeffreys (Oldroyd-B) branch. Although Oldroyd-B gives $N_2 \equiv 0$ in pure simple shear, in the present mixed planar extension--shear flow both closures approach $\lvert N_2 \rvert / N_1 = 0.5$ in the linear low-$Wi$ limit ($\tau_{11} \approx -\tau_{22} \approx 2\eta_p \dot{\epsilon}$); once $\lambda_1 \dot{\epsilon}$ approaches $1/2$, Oldroyd-B breaks $\tau_{11} + \tau_{22} = 0$ symmetry (diverging in $\tau_{11}$ while $\tau_{22}$ stays bounded), so a drop of $\lvert N_2 \rvert / N_1$ from 0.5 toward 0 serves as a direct diagnostic of extensional symmetry breaking and divergence onset. Normal stress differences feed back into height evolution through the conserved traction flux $\mathbf{J}_N = -(h_{\mathrm{eff}}^2 / \eta_{\mathrm{eff}})\frac{N_1 + N_2}{1 + \lvert\nabla_\perp h\rvert^2}\nabla_\perp h$; at fixed forcing rate $\dot{h}$, this flux scales as $\mathcal{O}(\lvert\nabla_\perp h\rvert^3)$ in pure simple shear ($\dot{\epsilon} = 0$, where $N_1 + N_2 = \frac{1}{2}N_1 \propto \dot{\gamma}^2$) and as $\mathcal{O}(\dot{\epsilon}\,\lvert\nabla_\perp h\rvert)$ in the low-$Wi$ mixed-flow regime ($N_1 + N_2 \approx 2\eta_p\dot{\epsilon}$), remaining cubic $\mathcal{O}(\varepsilon^3)$ in small-amplitude zero-mean surface perturbations ($h, \dot{h} \sim \varepsilon$) and hence leaving the linear dispersion unaltered. Window~I uses the hot spike-zone viscosity $\eta_{\mathrm{spike}}$ ($1.0\;\mathrm{Pa\cdot s}$ baseline for a-Si), whereas Window~II uses the flux-dependent radiation-enhanced viscosity $\eta_{\mathrm{rad}} = C_{\eta\Phi} / \dot{\Phi}$ (effective low-energy flux-scaled parameter $C_{\eta\Phi} \sim 10^{23}\;\mathrm{Pa\cdot cm^{-2}}$, consistent with keV-regime radiation-enhanced flow estimates~\cite{Madi2011,Vauth2007,George2010} and extrapolated from MeV-ion stress-relaxation measurements~\cite{Volkert1991}) for a-Si and freezes bulk metallic viscous flow between spikes. To respect the crystalline-metal constitutive boundary at 300~K, our phase-gated mode (\texttt{-{}-visc-amorph-only}) restricts both Window~I and Window~II viscoelastic flow to targets containing an active amorphous layer (\texttt{AmorphizationField}), while separating the continuum mass surface $h_{\mathrm{mass}}$ (which receives sputter/burst craters, atomic surface sinks, amorphous swelling, and spectral relaxation) from the rebuildable half-space bubble elastic-dome uplift $h_{\mathrm{el}}$ (evaluated with single-crystal Voigt--Reuss--Hill isotropic shear moduli $\mu_{\mathrm{VRH}}$ and superposed live as $h_{\mathrm{total}} = h_{\mathrm{mass}} + h_{\mathrm{el}}$ for surface normals, ray entry, and volume balance without artificially thickening overlying cap ligaments). In parametric sweeps where a target Deborah number $De = \lambda_1 / t_{\mathrm{spike}}$ is specified, $De$ acts as a dimensionless control parameter ($\lambda_1$ scaling with each cascade's $t_{\mathrm{spike}}$, which has a coefficient of variation of $\sim 3\%$ at fixed $E_0, \theta$), rather than a fixed temperature-dependent material relaxation time $\lambda_1(T)$.

\section{Multi-Seed Ensemble Results and Uncertainty Analysis}

All simulations were executed at 300~K, where thermal surface diffusion in Si ($Q_s = 2.1\;\mathrm{eV}$) is effectively frozen and $T$ stays below the dynamic recrystallization threshold, isolating viscoelastic and ballistic contributions. To quantify Monte Carlo sampling uncertainty from finite ion counts and stochastic collision histories, every low-to-moderate fluence matrix condition was replicated across 10 independent random seeds ($N_{\mathrm{seed}} = 10$), supplemented by 5-seed high-fluence micro-patch trajectories ($N = 40,960$ ions each) and 6 meso-scale $40 \times 40\;\mathrm{nm}^2$ grid-convergence runs ($N = 1.60 \times 10^6$ ions each). Specifically, the low-to-moderate fluence Ar$\to$Si matrices ($N = 400$) use an $8.0 \times 8.0\;\mathrm{nm}^2$ periodic domain on a $16\times 16$ FFT mesh ($\Delta = 5.0\;\Ang$); the He$\to$Si, Cu, Fe, and W matrices ($N = 300$), the intermediate-fluence $65^\circ$ Ar$\to$Si symmetry benchmark ($N = 4,096$, $\Phi = 1.00 \times 10^{16}\;\mathrm{cm}^{-2}$), and the high-fluence micro-patch runs ($N = 40,960$, $\Phi = 1.00 \times 10^{17}\;\mathrm{cm}^{-2}$) use a $6.4 \times 6.4\;\mathrm{nm}^2$ domain on a $16\times 16$ mesh ($\Delta = 4.0\;\Ang$); and the $40 \times 40\;\mathrm{nm}^2$ meso-scale domain uses $32\times 32$ ($\Delta = 12.5\;\Ang$) and $64\times 64$ ($\Delta = 6.25\;\Ang$) meshes. The full 10-seed parameter matrix (1,400 cumulative runs) and the 15-run high-fluence micro-patch ensemble execute within minutes on an 8-core desktop CPU, enabling systematic uncertainty quantification without sacrificing single-ion cascade resolution. All 1,901 distinct cumulative runs (1,421 primary benchmarks: 1,400 10-seed matrix + 15 micro-patch + 6 meso-scale, plus 480 additional four-target phase-gating ablation runs across G1 and Full Ungated; the 240 G2 runs coincide with the primary He baseline) passed host mass and helium species conservation checks (1,901/1,901), with global maximum surface volume errors of $9.31 \times 10^{-10}\;\Ang^3$ (10-seed matrix), $1.10 \times 10^{-7}\;\Ang^3$ ($6.4\;\mathrm{nm}$ high-fluence runs), and $7.21 \times 10^{-5}\;\Ang^3$ ($40\;\mathrm{nm}$ high-fluence runs), and all 280 single-event reference runs ($5.6 \times 10^5$ ions total) confirmed zero backscattered-ion contamination in projected-range profiles (280/280). Unless stated otherwise, results below report the ensemble mean $\pm$ sample SD (with two-sided Student-$t$ 95\% confidence intervals: $t_{0.975,9} = 2.262$ for $N_{\mathrm{seed}} = 10$ and $t_{0.975,4} = 2.776$ for $N_{\mathrm{seed}} = 5$), supplemented by medians and interquartile (IQR) or full $[\min, \max]$ ranges for skewed stress tails.

\subsection{Decoupled vs.\ Coupled Transport: Viscoelastic vs.\ Diffusive Regimes}

\begin{figure}[!htbp]
  \centering
  \includegraphics[width=0.88\textwidth]{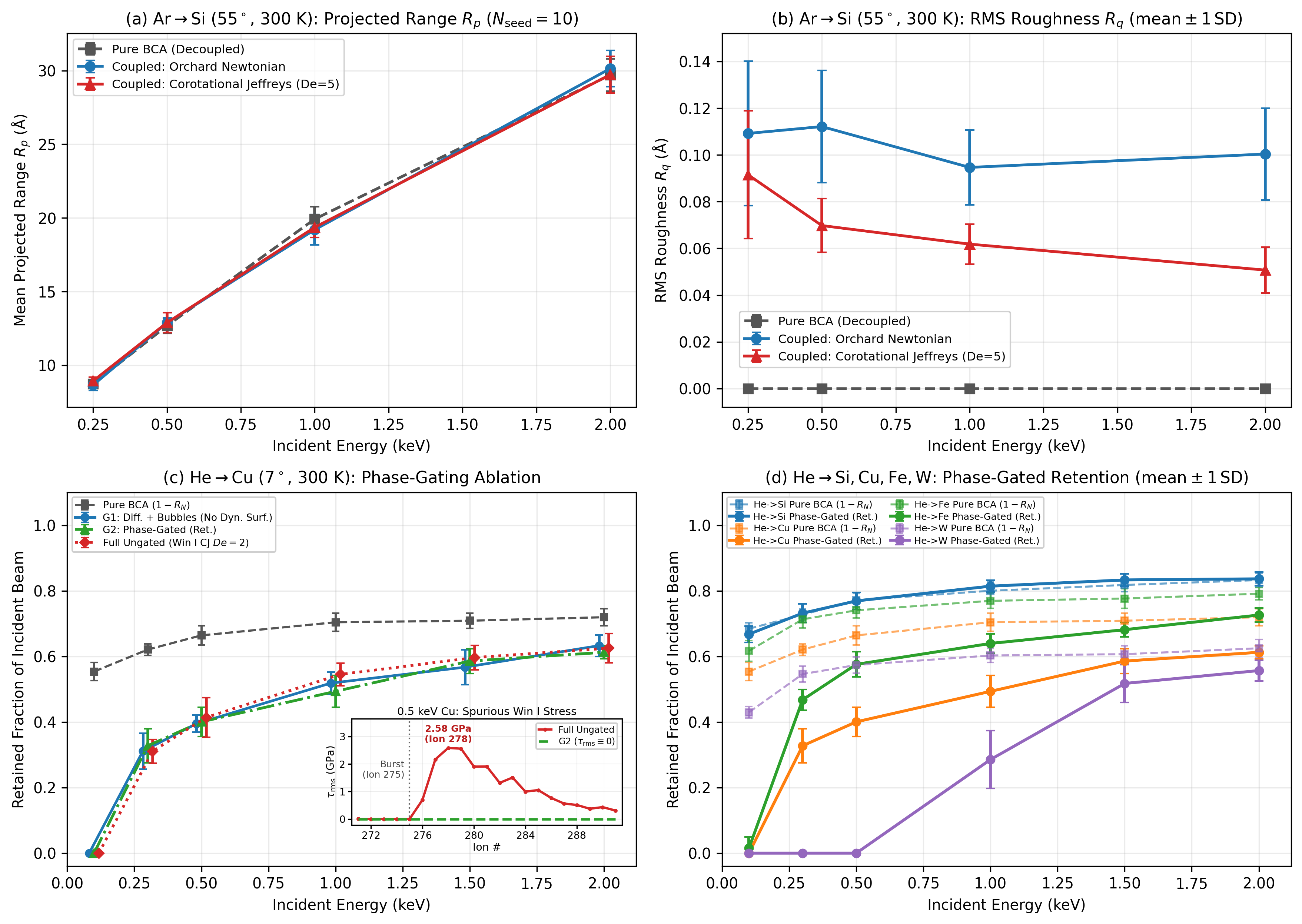}
  \caption{Ten-seed ensemble ablation comparing decoupled BCA and coupled transport at 300~K (error bars show $\pm 1\;\mathrm{SD}$, $N_{\mathrm{seed}} = 10$). (a,~b)~Mean projected range $R_p$ and RMS surface roughness $R_q$ for 0.25--2.0~keV Ar$\to$Si ($55^\circ$, $N = 400$). (c)~Surface-rheology and phase-gating ablation for 0.1--2.0~keV He$\to$Cu ($7^\circ$, $N = 300$) comparing the ballistic implantation ceiling Pure BCA ($1 - R_N$), diffusive/bubble-only evolution without a dynamic surface (G1), phase-gated surface evolution (G2, \texttt{-{}-visc-amorph-only}, disabling Window~I/II viscoelasticity on crystalline metals), and ungated Window~I corotational Jeffreys rheology (Full Ungated, $De = 2$); the inset tracks transient Window~I polymeric stress $\tau_{\mathrm{rms}}$ following a shallow bubble burst (Ion~275, 0.5~keV Cu), contrasting the spurious stress ramp in Full Ungated (peaking at $2.58\;\mathrm{GPa}$ at Ion~278) against identically zero stress ($\tau_{\mathrm{rms}} \equiv 0$) in G2. (d)~Phase-gated (\texttt{-{}-visc-amorph-only}) net beam retention (Ret.) versus the ballistic implantation ceiling ($1 - R_N$) for 0.1--2.0~keV He$\to$Si, Cu, Fe, and W ($7^\circ$, $N = 300$; lower error bars are clipped at zero for bounded non-negative retention).}
  \label{fig:ablation}
\end{figure}

Figure~\ref{fig:ablation} and Table~\ref{tab:ablation} summarize the 10-seed ablation statistics across all five systems. Under 0.25--2.0~keV Ar irradiation of Si ($55^\circ$, $\dot{\Phi} = 10^{15}\;\mathrm{cm}^{-2}\mathrm{s}^{-1}$, $N = 400$, fluence $6.25 \times 10^{14}\;\mathrm{cm}^{-2}$), the continuous amorphous film thickens smoothly from $h_a = 13.0 \pm 0.1\;\Ang$ to $58.9 \pm 0.9\;\Ang$ ($3.62 \pm 0.05\;\mathrm{nm}$ at 1.0~keV and $5.89 \pm 0.09\;\mathrm{nm}$ at 2.0~keV, saturating at $7.5\text{--}7.8\;\mathrm{nm}$ at $10^{17}\;\mathrm{cm}^{-2}$), consistent in scale and energy trend with cross-sectional TEM and ellipsometry measurements of Ar-irradiated a-Si ($\sim 2\text{--}3\;\mathrm{nm}$ at 1.0~keV~\cite{Madi2011}, rising to $\sim 5\text{--}7\;\mathrm{nm}$ across 0.25--2.0~keV trends reviewed in~\cite{MunozGarcia2014,Norris2019}), with the slightly thicker high-fluence saturation reflecting the absence of thermally activated dynamic annealing in the present model. Mean projected range $R_p$ rises from $8.93 \pm 0.27\;\Ang$ to $29.73 \pm 1.25\;\Ang$, with all three coupling levels overlapping within Monte Carlo sampling spread. Whereas decoupled BCA yields zero roughness ($R_q \equiv 0$), coupled Orchard Newtonian evolution maintains a sub-monolayer continuum height-field perturbation amplitude of $R_q = 0.095 \pm 0.016$ to $0.112 \pm 0.024\;\Ang$ across energy ($0.095 \pm 0.016\;\Ang$ at 1.0~keV; $0.100 \pm 0.020\;\Ang$ at 2.0~keV). Activating corotational Jeffreys memory ($De = 5$) monotonically lowers this continuum perturbation amplitude as the amorphous film thickens---from $0.092 \pm 0.027\;\Ang$ at 0.25~keV down to $0.051 \pm 0.010\;\Ang$ at 2.0~keV. Seed-paired log-ratio statistics confirm consistent suppression well below unity: the geometric mean ratio $R_q / R_{q,\mathrm{Newt}}$ is $0.66$ (95\% CI $[0.55, 0.78]$; paired difference $-0.033 \pm 0.019\;\Ang$, $t = -5.35$) at 1.0~keV and $0.51$ (95\% CI $[0.43, 0.60]$; paired difference $-0.050 \pm 0.021\;\Ang$, $t = -7.44$, arithmetic mean ratio $0.52 \pm 0.12$) at 2.0~keV.

In contrast, 0.1--2.0~keV He irradiation of Si, Cu, Fe, and W ($7^\circ$, $\dot{\Phi} = 10^{16}\;\mathrm{cm}^{-2}\mathrm{s}^{-1}$, $N = 300$, fluence $7.32 \times 10^{14}\;\mathrm{cm}^{-2}$) is governed by strong front-surface reflection (up to $R_N = 0.563 \pm 0.040$ for 0.1~keV He$\to$W) and near-surface interstitial He diffusion and outgassing. Across all 24 He target--energy combinations, coupled evolution leaves the ballistic stopping range intact: phase-gated $R_p$ agrees with pure BCA within $\le 2.0\%$ for 16/24 conditions and within $\le 3.9\%$ across all 24/24 conditions (maximum relative shift $3.85\%$ at 0.3~keV He$\to$Fe, $33.5 \pm 1.4$ vs.\ $34.8 \pm 1.3\;\Ang$; 2.0~keV values are tabulated in Table~\ref{tab:ablation}, where W penetrates deeper at $139.7 \pm 7.1\;\Ang$ than Fe at $128.2 \pm 4.8\;\Ang$ and Cu at $109.6 \pm 5.4\;\Ang$ owing to W's lower atomic density $\rho_{\mathrm{at}} = 0.0631\;\Ang^{-3}$ vs.\ $0.0849$ and $0.0847\;\Ang^{-3}$ and smaller elastic transfer factor $\gamma$). To isolate surface-rheology effects from gas-transport physics on crystalline metals, Fig.~\ref{fig:ablation}c presents a four-way ablation on 0.1--2.0~keV He$\to$Cu comparing the ballistic implantation ceiling (frozen-transport upper bound, $1 - R_N$), diffusive/bubble kinetics without a dynamic surface (G1), phase-gated surface evolution (\texttt{-{}-visc-amorph-only}, G2, disabling Window~I/II viscoelasticity on crystalline metals), and ungated Window~I corotational Jeffreys rheology at $De = 2$ (Full Ungated). On net retention, G1, G2, and Full Ungated collapse onto a single curve within sampling spread across the entire energy range (at 2.0~keV Cu: $0.633 \pm 0.033$, $0.612 \pm 0.019$, and $0.625 \pm 0.044$; $\mathrm{G2} - \mathrm{G1} = -2.0 \pm 3.7$~pp and $\mathrm{G2} - \mathrm{Full} = -1.3 \pm 4.1$~pp, with matching shallow-bubble burst counts of $7.9 \pm 2.3$, $8.1 \pm 2.3$, and $8.1 \pm 2.7$), confirming that metallic He retention is decoupled from surface viscoelastic leveling (consistent with full four-target ablation checks across Si, Cu, Fe, and W, Fig.~\ref{fig:s1}). However, the Fig.~\ref{fig:ablation}c inset demonstrates why phase-gating is physically required: when Window~I viscoelasticity is left ungated on 300~K crystalline Cu, a single shallow bubble rupture (Ion~275 in a representative 0.5~keV Cu trajectory) creates a steep pinhole crater that excites an unphysical multi-step polymeric stress ramp (peaking at $2.58\;\mathrm{GPa}$ at Ion~278) and artificially damps surface roughness ($R_q$ suppressed by $42\%\text{--}51\%$ at 1.0--2.0~keV), whereas phase-gated G2 maintains $\tau_{\mathrm{rms}} \equiv 0$ across all cascades while preserving physical mass-surface topography ($R_q \approx 0.09\text{--}0.12\;\Ang$). We therefore adopt the phase-gated (\texttt{-{}-visc-amorph-only}) baseline for the four-target comparison in Fig.~\ref{fig:ablation}d and Table~\ref{tab:ablation}.

\begin{table}[!htbp]
  \centering
  \caption{Ten-seed ensemble ablation statistics at 300~K (fluences $6.25\text{--}7.32 \times 10^{14}\;\mathrm{cm}^{-2}$; values denote mean $\pm$ SD across $N_{\mathrm{seed}} = 10$; net retention is normalized to total incident ions, with Pure BCA giving the ballistic implantation ceiling $1 - R_N$ and He coupled rows using the phase-gated \texttt{-{}-visc-amorph-only} closure). Here $h_{a,\mathrm{eq}} = \int A_{\mathrm{am}}(z)\,\mathrm{d}z$ is the volume-integrated equivalent amorphous thickness of voxels with $f_a \ge 0.85$ (critical nuclear energy density $E_{\mathrm{am}}^{\mathrm{crit}} = 0.55\;\mathrm{eV/\Ang^3}$, heterogeneous gain $\gamma_{\mathrm{het}} = 1.5$): for 1.0--2.0~keV Ar$\to$Si this corresponds to a laterally continuous solid amorphous film ($\max A_{\mathrm{am}} = 1.00$), whereas for low-fluence 0.5--2.0~keV He$\to$Si it integrates dispersed, laterally discontinuous amorphous pockets ($\max A_{\mathrm{am}} = 0.42\text{--}0.43$, $\max \bar{f}_a \approx 0.68\text{--}0.69$) distributed across the $\sim 200\;\Ang$ light-ion track in the absence of light-ion dynamic annealing.}
  \label{tab:ablation}
  \scriptsize
  \setlength{\tabcolsep}{3.5pt}
  \resizebox{\textwidth}{!}{%
  \begin{tabular}{@{}llrrrrr@{}}
    \toprule
    System \& Energy & Model & $R_p$ ($\Ang$) & $R_N$ & $h_{a,\mathrm{eq}}$ ($\Ang$) & $R_q$ ($\Ang$) & Net Retention \\
    \midrule
    1.0~keV Ar$\to$Si ($55^\circ, N=400$) & Pure BCA & $19.92 \pm 0.85$ & $0.076 \pm 0.010$ & $36.5 \pm 0.6$ & 0 & $0.924 \pm 0.010$ \\
    1.0~keV Ar$\to$Si ($55^\circ, N=400$) & Coupled Newt. & $19.20 \pm 1.04$ & $0.072 \pm 0.012$ & $36.2 \pm 0.9$ & $0.095 \pm 0.016$ & $0.928 \pm 0.012$ \\
    1.0~keV Ar$\to$Si ($55^\circ, N=400$) & Coupled Corot.\ ($De=5$) & $19.36 \pm 0.69$ & $0.075 \pm 0.018$ & $36.2 \pm 0.5$ & $0.062 \pm 0.009$ & $0.925 \pm 0.018$ \\
    2.0~keV Ar$\to$Si ($55^\circ, N=400$) & Pure BCA & $29.70 \pm 1.09$ & $0.069 \pm 0.010$ & $59.3 \pm 1.2$ & 0 & $0.931 \pm 0.010$ \\
    2.0~keV Ar$\to$Si ($55^\circ, N=400$) & Coupled Newt. & $30.14 \pm 1.23$ & $0.078 \pm 0.016$ & $58.9 \pm 1.3$ & $0.100 \pm 0.020$ & $0.922 \pm 0.016$ \\
    2.0~keV Ar$\to$Si ($55^\circ, N=400$) & Coupled Corot.\ ($De=5$) & $29.73 \pm 1.25$ & $0.076 \pm 0.010$ & $58.9 \pm 0.9$ & $0.051 \pm 0.010$ & $0.924 \pm 0.010$ \\
    \midrule
    0.1~keV He$\to$W ($7^\circ, N=300$) & Pure BCA / Phase-Gated & $20.6 \pm 0.8$ / $20.7 \pm 1.0$ & $0.571 \pm 0.017$ / $0.563 \pm 0.040$ & --- & $0$ / $0.000 \pm 0.000$ & $0.429 \pm 0.017$ / $0.000 \pm 0.000$ \\
    1.0~keV He$\to$W ($7^\circ, N=300$) & Pure BCA / Phase-Gated & $88.8 \pm 1.9$ / $88.1 \pm 3.3$ & $0.397 \pm 0.021$ / $0.405 \pm 0.042$ & --- & $0$ / $0.096 \pm 0.023$ & $0.603 \pm 0.021$ / $0.285 \pm 0.088$ \\
    2.0~keV He$\to$W ($7^\circ, N=300$) & Pure BCA / Phase-Gated & $135.4 \pm 6.8$ / $139.7 \pm 7.1$ & $0.375 \pm 0.027$ / $0.380 \pm 0.024$ & --- & $0$ / $0.075 \pm 0.013$ & $0.625 \pm 0.027$ / $0.557 \pm 0.031$ \\
    0.5~keV He$\to$Cu ($7^\circ, N=300$) & Pure BCA / Phase-Gated & $40.6 \pm 1.6$ / $41.6 \pm 1.8$ & $0.336 \pm 0.029$ / $0.346 \pm 0.011$ & --- & $0$ / $0.102 \pm 0.048$ & $0.664 \pm 0.029$ / $0.400 \pm 0.045$ \\
    2.0~keV He$\to$Cu ($7^\circ, N=300$) & Pure BCA / Phase-Gated & $111.6 \pm 4.0$ / $109.6 \pm 5.4$ & $0.281 \pm 0.026$ / $0.285 \pm 0.025$ & --- & $0$ / $0.086 \pm 0.020$ & $0.719 \pm 0.026$ / $0.612 \pm 0.019$ \\
    0.5~keV He$\to$Fe ($7^\circ, N=300$) & Pure BCA / Phase-Gated & $47.3 \pm 1.4$ / $49.1 \pm 2.4$ & $0.260 \pm 0.023$ / $0.257 \pm 0.025$ & --- & $0$ / $0.072 \pm 0.012$ & $0.740 \pm 0.023$ / $0.576 \pm 0.038$ \\
    2.0~keV He$\to$Fe ($7^\circ, N=300$) & Pure BCA / Phase-Gated & $127.1 \pm 5.1$ / $128.2 \pm 4.8$ & $0.209 \pm 0.018$ / $0.205 \pm 0.014$ & --- & $0$ / $0.057 \pm 0.009$ & $0.791 \pm 0.018$ / $0.726 \pm 0.021$ \\
    0.5~keV He$\to$Si ($7^\circ, N=300$) & Pure BCA / Phase-Gated & $72.8 \pm 3.1$ / $73.3 \pm 4.4$ & $0.229 \pm 0.021$ / $0.231 \pm 0.026$ & $17.0 \pm 0.6$ / $16.6 \pm 1.5$ & $0$ / $0.044 \pm 0.023$ & $0.771 \pm 0.021$ / $0.769 \pm 0.026$ \\
    2.0~keV He$\to$Si ($7^\circ, N=300$) & Pure BCA / Phase-Gated & $214.7 \pm 9.0$ / $216.6 \pm 5.9$ & $0.167 \pm 0.021$ / $0.164 \pm 0.021$ & $63.1 \pm 3.3$ / $61.5 \pm 2.0$ & $0$ / $0.033 \pm 0.006$ & $0.833 \pm 0.021$ / $0.836 \pm 0.021$ \\
    \bottomrule
  \end{tabular}%
  }
\end{table}

Across all 18 metallic conditions ($E_m^{\mathrm{He}} \approx 0.06\text{--}0.08\;\mathrm{eV}$~\cite{Trinkaus2003,Becquart2006,Fu2005,Gonzalez2014JMS}), the pure-BCA ballistic implantation ceiling ($1 - R_N$) overpredicts phase-gated net retention by $6.5 \pm 3.5$ (2.0~keV He$\to$Fe, 95\% CI $\pm 2.5$; $6.8 \pm 4.6$ at 2.0~keV He$\to$W, 95\% CI $\pm 3.3$) to $60.2 \pm 4.9$ (0.1~keV He$\to$Fe, 95\% CI $\pm 3.5$) percentage points, with every lower 95\% CI bound remaining positive. Moreover, Fig.~\ref{fig:ablation}d reveals a mass-dependent displacement-threshold separation absent from pure BCA. Because our cascade kernel gates arc-dpa Frenkel-pair generation on actual super-threshold binary recoils against a directional displacement tensor ($E_{d,\min} = 17, 20, 41\;\mathrm{eV}$ and $E_{d,\mathrm{avg}} = 40, 30, 90\;\mathrm{eV}$ for Fe, Cu, and W~\cite{Konobeyev2017}), all three metals exhibit near-zero retention at 0.1~keV ($0.000 \pm 0.000$ in Cu and W, $0.015 \pm 0.034$ in Fe; e.g., all $131.0 \pm 12.1$ implanted He atoms in 0.1~keV phase-gated He$\to$W with $R_N = 0.563 \pm 0.040$ outgas, versus the $0.429 \pm 0.017$ pure-BCA $1 - R_N$ ceiling). Above 0.1~keV, Fe ($\gamma = 0.250$) and Cu ($\gamma = 0.223$) readily exceed $E_{d,\min}$ ($T_{\max} = 67\text{--}75\;\mathrm{eV}$ at 0.3~keV) and climb smoothly as implantation deepens and intrinsic vacancy density grows: phase-gated retention rises from $0.468 \pm 0.032$ to $0.726 \pm 0.021$ in Fe and from $0.327 \pm 0.052$ to $0.612 \pm 0.019$ in Cu over 0.3--2.0~keV, retaining 86\%--91\% of implanted He by 2.0~keV. Tungsten, by contrast, has a much smaller elastic transfer factor ($\gamma = 0.0834$), creating a sharp three-stage progression: (i)~from 0.1 to 0.5~keV ($T_{\max} = 8.3\text{--}41.7\;\mathrm{eV}$, sub-threshold through 0.3~keV and exceeding $E_{d,\min}$ by only $0.7\;\mathrm{eV}$ inside a narrow $\theta_{\mathrm{CM}} \ge 165.1^\circ$ cone at 0.5~keV), phase-gated retention remains identically zero ($0.000 \pm 0.000$ across all 10/10 seeds at 0.1, 0.3, and 0.5~keV, with all $172.9 \pm 8.9$ implanted He outgassing at 0.5~keV vs.\ the $0.574 \pm 0.025$ ballistic $1 - R_N$ ceiling), consistent with classic single-crystal W thermal-desorption experiments~\cite{Kornelsen1972} (see also~\cite{Hammond2017,Becquart2006}; where 300--500~eV trapping onsets reflect crystallographic orientation, pre-existing defects, or self-trapping); (ii)~at 1.0~keV ($T_{\max} = 83.4\;\mathrm{eV}$, between $E_{d,\min}$ and $E_{d,\mathrm{avg}} = 90\;\mathrm{eV}$), just $2.5 \pm 1.3$ seed nanobubbles nucleate per 300 ions from discrete $\langle 100 \rangle$ ballistic displacements ($3.4 \pm 1.9$ surviving vacancies in the matched-seed 10-seed pure-BCA reference, zero He self-trapping trap-mutation events in all 10/10 seeds) and amplify via $13.7 \pm 3.9$ gross overpressurized SIA-emission / loop-punching attempts (including reversible bulk SIA--bubble backflow recombination, leaving $12.8 \pm 3.8$ net surviving vacancies at $\mathrm{He/V} = 6.7 \pm 0.6$ matched by free-surface SIA escape under host mass conservation), lifting retention to $0.285 \pm 0.088$ ($85.6 \pm 26.4$ trapped, $93.0 \pm 30.2$ outgassed, $121.4 \pm 12.5$ backscattered); and (iii)~at 1.5--2.0~keV ($T_{\max} = 125.1\text{--}166.8\;\mathrm{eV} > E_{d,\mathrm{avg}}$, above the isotropic threshold $E_0 \approx 1.08\;\mathrm{keV}$), intrinsic ballistic vacancy production surges an order of magnitude ($31.5 \pm 4.2$ and $80.2 \pm 5.3$ in pure BCA), nucleating $16.9 \pm 2.5$ and $30.2 \pm 2.9$ bubbles ($27.2 \pm 3.3$ and $44.2 \pm 5.1$ surviving vacancies, easing $\mathrm{He/V}$ to $5.7 \pm 0.6$ and $3.8 \pm 0.4$ and reducing gross SIA emission attempts to $8.3 \pm 1.3$ and $5.0 \pm 2.3$). Combined with W's deeper projected range, surface outgassing drops to $30.5 \pm 13.2$ (1.5~keV) and $19.1 \pm 3.1$ (2.0~keV) atoms, bringing phase-gated He$\to$W retention to $0.517 \pm 0.057$ (1.5~keV) and $0.557 \pm 0.031$ (2.0~keV, 90\% of implanted He retained). Once all three metals clear their displacement thresholds, phase-gated retention converges smoothly toward each target's $1 - R_N$ ballistic implantation ceiling in the monotonic ordering $\mathrm{Si}\;(0.836) > \mathrm{Fe}\;(0.726) > \mathrm{Cu}\;(0.612) > \mathrm{W}\;(0.557)$ at 2.0~keV. At 0.5~keV in Cu and Fe, phase-gated transport satisfies exact integer species balance: Cu ($103.7 \pm 3.2$ backscattered, $R_N = 0.346 \pm 0.011$) traps $119.9 \pm 13.2$ He in nanobubbles ($32.4 \pm 4.4$ bubbles, $\mathrm{He/V} = 1.06 \pm 0.04$, $0.2 \pm 0.6$ in interstitial clusters) while releasing $76.2 \pm 11.3$ through the surface, lowering retention from $0.664 \pm 0.029$ to $0.400 \pm 0.045$ (matched-seed difference $26.4 \pm 5.6$ percentage points); Fe ($77.0 \pm 7.6$ backscattered, $R_N = 0.257 \pm 0.025$) traps $172.7 \pm 11.5$ in nanobubbles ($51.9 \pm 3.7$ bubbles, $\mathrm{He/V} = 1.65 \pm 0.11$, $0.0 \pm 0.0$ in interstitial clusters) while releasing $50.3 \pm 10.7$, lowering retention from $0.740 \pm 0.023$ to $0.576 \pm 0.038$ (matched-seed difference $16.5 \pm 4.7$ percentage points). In Si, interstitial He diffusion is governed by a high activation barrier ($E_m^{\mathrm{He}} = Q_D = 1.26\;\mathrm{eV}$ [$29\;\mathrm{kcal/mol}$], $D_0 = 0.11\;\mathrm{cm}^2/\mathrm{s}$, and cavity solution enthalpy $H_S = 0.48\;\mathrm{eV}$ from high-temperature permeation measurements~\cite{VanWieringen1956}, consistent with the $1.38\;\mathrm{eV}$ \emph{ab initio} Hartree--Fock interstitial migration barrier~\cite{Estreicher1997}), so room-temperature interstitial mobility is negligible and phase-gated retention ($0.668 \pm 0.025$ to $0.836 \pm 0.021$) stays within $0.2\text{--}1.7$ percentage points of the pure-BCA $1 - R_N$ ceiling across 0.1--2.0~keV, well within sampling spread.

\subsection{Deborah-Number Phase Diagram and Envelope Robustness}

\begin{figure}[!htbp]
  \centering
  \includegraphics[width=0.96\textwidth]{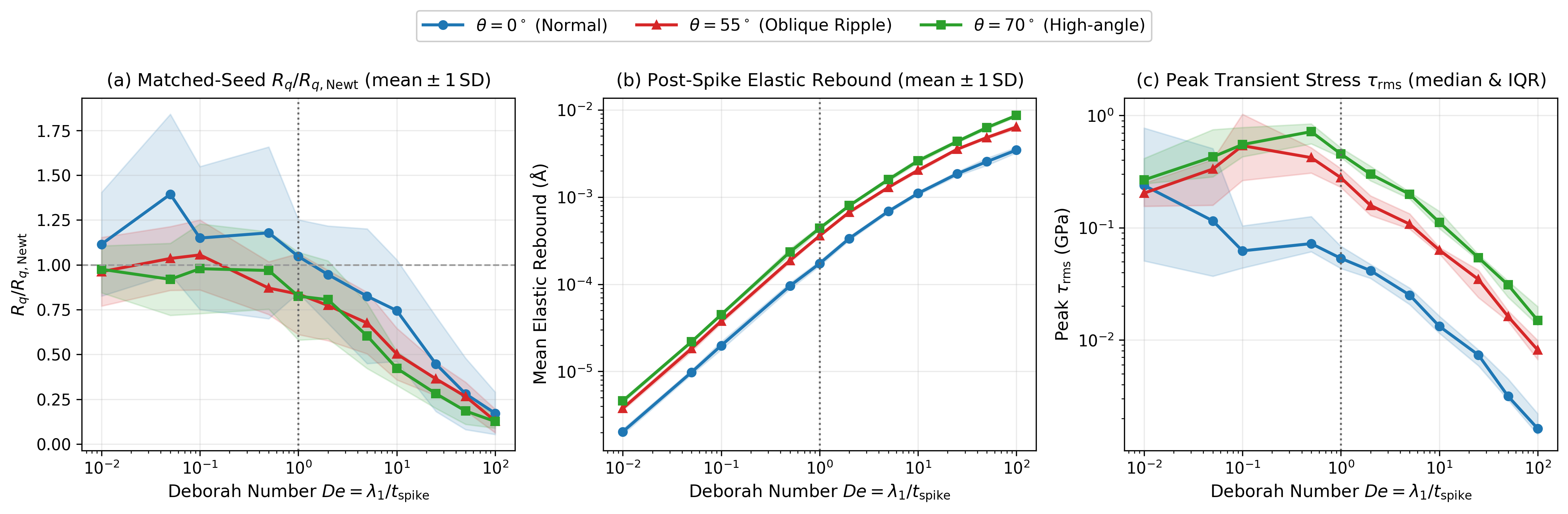}
  \caption{Ten-seed Deborah-number phase diagram for 1.0~keV Ar$\to$Si at 300~K ($N = 400$, $\dot{\Phi} = 10^{15}\;\mathrm{cm}^{-2}\mathrm{s}^{-1}$): (a)~matched-seed normalized roughness $R_q / R_{q,\mathrm{Newt}}$ (mean $\pm 1\;\mathrm{SD}$), (b)~mean post-spike elastic rebound amplitude (mean $\pm 1\;\mathrm{SD}$), and (c)~peak transient polymeric stress $\tau_{\mathrm{rms}}$ (median and interquartile range, IQR).}
  \label{fig:deborah}
\end{figure}

Figure~\ref{fig:deborah} maps the 10-seed $(De, \theta)$ response of 1.0~keV Ar$\to$Si (300~K, $N = 400$; at $55^\circ$, ensemble mean $t_{\mathrm{bal}} = 56.1 \pm 1.7\;\mathrm{fs}$, $t_{\mathrm{spike}} = 0.422 \pm 0.011\;\mathrm{ps}$) across $De \in [10^{-2}, 10^2]$ and $\theta \in \{0^\circ, 55^\circ, 70^\circ\}$. Below $De = 1$, ensemble-mean matched-seed roughness ratios converge to the Newtonian limit ($R_q / R_{q,\mathrm{Newt}} = 1.12 \pm 0.29$, $0.96 \pm 0.19$, and $0.98 \pm 0.13$ at $0^\circ$, $55^\circ$, and $70^\circ$ for $De = 0.01$); the finite scatter at $De = 0.01$ (largest at $0^\circ$, where absolute Newtonian $R_q \approx 0.044\;\Ang$ is smallest) reflects chaotic trajectory decoherence of discrete BCA cascades under $\mathcal{O}(10^{-5}\;\Ang)$ initial surface perturbations (yielding an independent-realization ratio spread $\sim \sqrt{2}\,\mathrm{CV}$ while leaving the ensemble mean near unity). Across $De \in [10^{-2}, 10^2]$, mean post-spike elastic rebound rises monotonically across more than three decades with tight ensemble dispersion (coefficient of variation 2.4\%--7.4\% at $55^\circ$)---scaling linearly ($\propto De$) for $De < 1$ before rolling over above $De \sim 1$, from $(3.77 \pm 0.20) \times 10^{-6}\;\Ang$ at $De = 0.01$ to $(6.34 \pm 0.31) \times 10^{-3}\;\Ang$ at $De = 100$ for $55^\circ$, while maintaining the angular ordering $70^\circ > 55^\circ > 0^\circ$ throughout. Elastic recovery suppresses net roughness growth to $R_q / R_{q,\mathrm{Newt}} = 0.17 \pm 0.12$ ($0^\circ$), $0.13 \pm 0.07$ ($55^\circ$, 95\% CI $\pm 0.05$), and $0.13 \pm 0.04$ ($70^\circ$) at $De = 100$. At fixed zero-shear viscosity $\eta_0$, increasing $De = \lambda_1 / t_{\mathrm{spike}}$ lengthens $\lambda_1$ and therefore lowers the polymeric modulus $G_p = \eta_p / \lambda_1 \propto De^{-1}$; compounded by elastic roughness suppression reducing local slopes $\lvert\nabla h\rvert$ and strain rates $\dot{\gamma}$ at $De \gg 1$, peak transient polymeric stress $\tau_{\mathrm{rms}}$ (plotted as median and IQR in Fig.~\ref{fig:deborah}c to avoid negative lower bounds on the log axis, matching Fig.~\ref{fig:constitutive}b) declines overall from $0.239\;\mathrm{GPa}$ at $De = 0.01$ to $0.0016\;\mathrm{GPa}$ at $De = 100$ under normal incidence ($0^\circ$), while for oblique incidence ($55^\circ\text{--}70^\circ$) it peaks in the viscoelastic crossover window $De \sim 0.1\text{--}0.5$---reaching medians of $0.539\;\mathrm{GPa}$ (IQR $0.264\text{--}1.027\;\mathrm{GPa}$) at $55^\circ$, $De = 0.1$ ($0.421\;\mathrm{GPa}$, IQR $0.307\text{--}0.516\;\mathrm{GPa}$ at $De = 0.5$) and $0.718\;\mathrm{GPa}$ (IQR $0.560\text{--}0.843\;\mathrm{GPa}$) at $70^\circ$, $De = 0.5$---before falling 48--66$\times$ from their peaks to $0.0081\;\mathrm{GPa}$ (IQR $0.0067\text{--}0.0099\;\mathrm{GPa}$) and $0.0149\;\mathrm{GPa}$ (IQR $0.0136\text{--}0.0198\;\mathrm{GPa}$) at $De = 100$. Cross-checking temporal pulse shapes at $55^\circ$ and $De = 5$ across 10 seeds yields nearly identical rebound amplitudes---$(1.29 \pm 0.04)$, $(1.27 \pm 0.05)$, and $(1.27 \pm 0.06) \times 10^{-3}\;\Ang$ for exponential, Gaussian, and box-step envelopes---with $R_q$ ($0.062 \pm 0.009$, $0.057 \pm 0.010$, $0.056 \pm 0.010\;\Ang$) and median peak stress ($0.108\;\mathrm{GPa}$ [IQR $0.097\text{--}0.133$], $0.124\;\mathrm{GPa}$ [IQR $0.103\text{--}0.138$], $0.119\;\mathrm{GPa}$ [IQR $0.094\text{--}0.135$]) overlapping closely, confirming insensitivity to pulse-shape details.

\subsection{Constitutive Divergence and Cross-Material Timescale Contrast}

\begin{figure}[!htbp]
  \centering
  \includegraphics[width=0.90\textwidth]{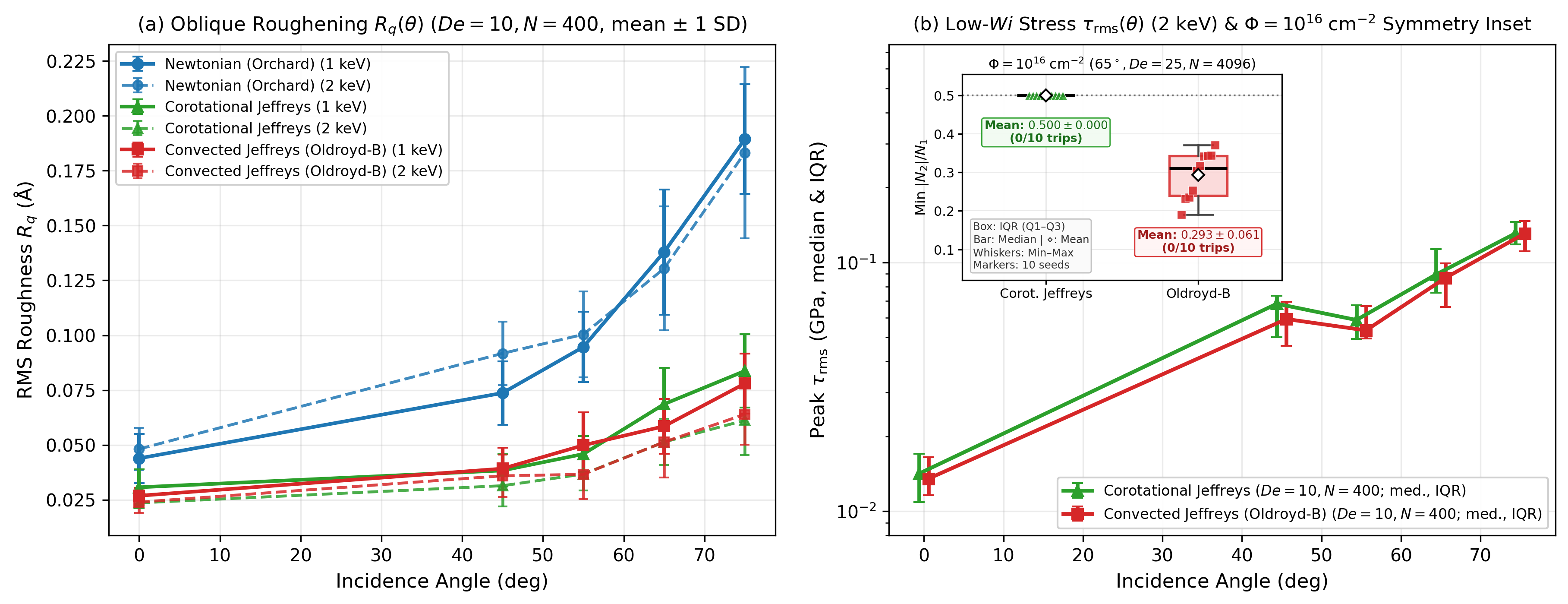}
  \caption{Ten-seed oblique-incidence constitutive comparison for Ar$\to$Si at 300~K: (a)~RMS roughness $R_q(\theta)$ at 1.0~keV (solid) and 2.0~keV (dashed; $De = 10$, $N = 400$, mean $\pm 1\;\mathrm{SD}$), and (b)~low-$Wi$ peak polymeric stress $\tau_{\mathrm{rms}}(\theta)$ at 2.0~keV ($De = 10$, $N = 400$, median and IQR), where corotational Jeffreys and Oldroyd-B overlap closely. The upper-left inset shows the 10-seed $\min\lvert N_2 \rvert / N_1$ distribution at intermediate fluence $\Phi = 1.00 \times 10^{16}\;\mathrm{cm}^{-2}$ (2.0~keV Ar$\to$Si, $65^\circ$, $De = 25$, $N = 4,096$; box = IQR $Q_1\text{--}Q_3$, bar = median, diamond = mean, whiskers = min--max, markers = all 10 seeds), demonstrating 10/10 deterministic pre-blowup symmetry breaking in Oldroyd-B ($0.293 \pm 0.061$, 0/10 trips) versus exact invariance ($0.500 \pm 0.000$, 0/10 trips) in corotational Jeffreys.}
  \label{fig:constitutive}
\end{figure}

Figure~\ref{fig:constitutive} contrasts the Newtonian Orchard, corotational Jeffreys, and convected Jeffreys (Oldroyd-B) closures across 10 independent seeds under oblique Ar$\to$Si irradiation. At moderate fluence ($N = 400$, $De = 10$), slopes remain small ($\max\lvert\nabla h\rvert < 0.08$) and both viscoelastic closures suppress $R_q$ by 30\%--67\% across $0^\circ\text{--}75^\circ$ (48\%--67\% for oblique incidence $45^\circ\text{--}75^\circ$, with thicker 2.0~keV amorphous films suppressing $R_q$ even further than 1.0~keV, consistent with Fig.~\ref{fig:ablation}b) while sharing nearly identical median peak stresses ($0.013\text{--}0.155\;\mathrm{GPa}$ across 1.0--2.0~keV; $0.014\text{--}0.131\;\mathrm{GPa}$ at 2.0~keV in Fig.~\ref{fig:constitutive}b main curves) and low-$Wi$ planar-symmetry ratios ($\lvert N_2 \rvert / N_1 = 0.4994\text{--}0.5000$, where $\tau_{11} \approx -\tau_{22}$). Raising the fluence to $\Phi = 1.00 \times 10^{16}\;\mathrm{cm}^{-2}$ (2.0~keV Ar$\to$Si, $65^\circ$, $De = 25$, $N = 4,096$ on the $6.4 \times 6.4\;\mathrm{nm}^2$ micro-patch; Fig.~\ref{fig:constitutive}b inset) leaves both viscoelastic branches in the pre-blowup regime (0/10 fuse trips in both closures) while Newtonian evolution roughens to $R_q = 0.226 \pm 0.154\;\Ang$ (max $0.481\;\Ang$). Although both viscoelastic closures maintain similarly flat surfaces ($R_q = 0.035 \pm 0.016\;\Ang$ for corotational Jeffreys vs.\ $0.034 \pm 0.011\;\Ang$ for Oldroyd-B) and reach comparable transient peak stresses (medians $26.9\;\mathrm{GPa}$ [IQR $18.9\text{--}35.7$] vs.\ $32.6\;\mathrm{GPa}$ [IQR $24.7\text{--}38.5$]), their normal-stress symmetry separates cleanly across every realization (Fig.~\ref{fig:constitutive}b inset): corotational Jeffreys holds exact traceless planar symmetry across all 10/10 seeds ($\min\lvert N_2 \rvert / N_1 = 0.5000 \pm 0.0000$, 0/10 trips), whereas Oldroyd-B breaks extensional symmetry in all 10/10 seeds---falling to $\min\lvert N_2 \rvert / N_1 = 0.293 \pm 0.061$ (median $0.311$, IQR $0.240\text{--}0.343$, full range $[0.190, 0.371]$, 0/10 trips)---demonstrating deterministic pre-divergence symmetry breaking ahead of the high-fluence fuse trips analyzed below.

\begin{figure}[!htbp]
  \centering
  \includegraphics[width=0.90\textwidth]{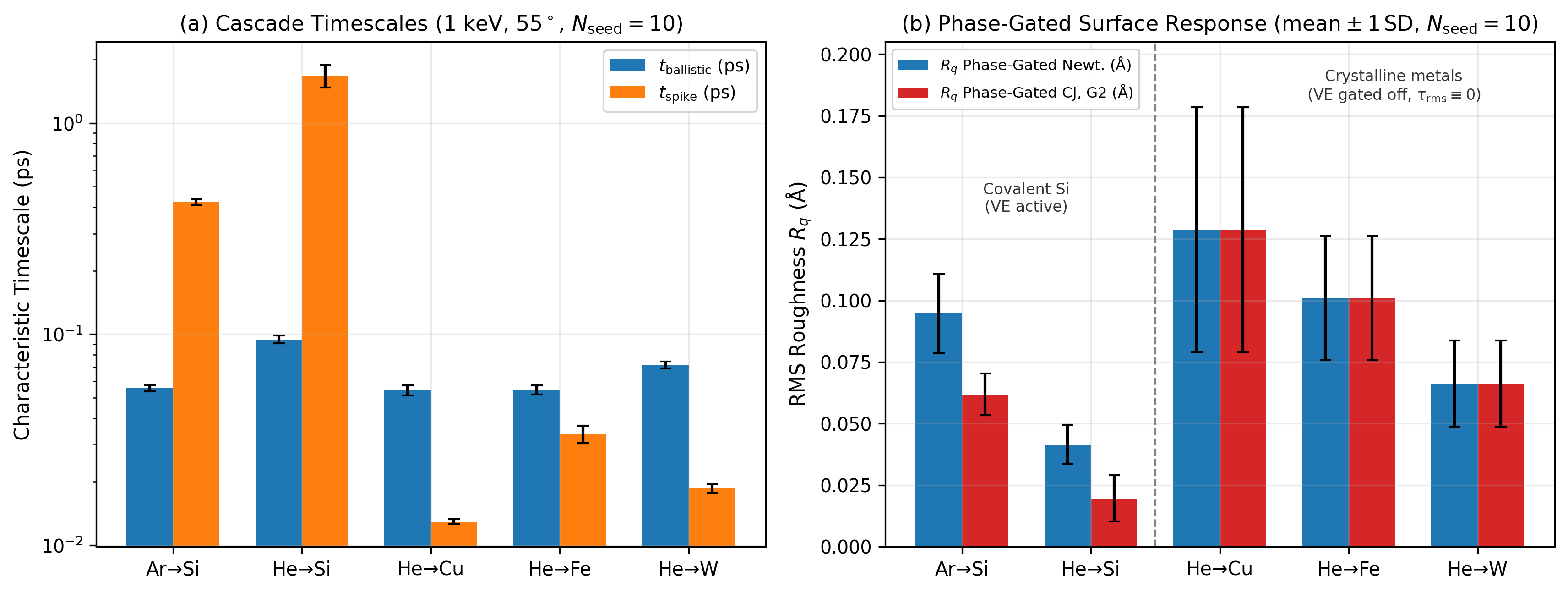}
  \caption{Ten-seed cross-material comparison across Ar$\to$Si and He$\to$Si, Cu, Fe, and W at 1.0~keV, $55^\circ$, and 300~K under the phase-gated G2 baseline (\texttt{-{}-visc-amorph-only}, applied identically to both Newtonian and corotational Jeffreys branches; error bars denote $\pm 1\;\mathrm{SD}$): (a)~ballistic traversal time $t_{\mathrm{bal}}$ versus thermal-spike cooling time $t_{\mathrm{spike}}$, and (b)~surface roughness $R_q$ under phase-gated Newtonian versus corotational Jeffreys ($De = 5$) rheology, where Window~I/II viscoelasticity acts on the two covalent Si targets ($h_{a,\mathrm{eq}} = 36.2 \pm 0.5\;\Ang$ continuous film for Ar$\to$Si; $32.7 \pm 1.6\;\Ang$ pocket-integrated equivalent thickness for He$\to$Si) and is gated off ($\tau_{\mathrm{rms}} \equiv 0$, yielding identical Newtonian and G2 $R_q$) on crystalline Cu, Fe, and W.}
  \label{fig:crossmat}
\end{figure}

Cross-material ensemble benchmarking at 1.0~keV and $55^\circ$ using the phase-gated G2 baseline (\texttt{-{}-visc-amorph-only}, Fig.~\ref{fig:crossmat}) confirms that thermal-spike cooling times for He in Cu, Fe, and W ($13.0 \pm 0.3$, $33.7 \pm 3.1$, and $18.6 \pm 0.9\;\mathrm{fs}$) are 1--2 orders of magnitude shorter than in a-Si ($0.423 \pm 0.013\;\mathrm{ps}$ for Ar$\to$Si and $1.68 \pm 0.21\;\mathrm{ps}$ for He$\to$Si, a conservative lower bound on the separation given our thick-film a-Si $D_{\mathrm{th}}$), cleanly separating the diffusive gas-transport regime of light He on crystalline metals from the viscoelastic amorphous-film regime on Si. Consistently, Fig.~\ref{fig:crossmat}b (where both the Newtonian and corotational Jeffreys branches share the \texttt{-{}-visc-amorph-only} phase gate) shows viscoelastic roughness suppression strictly in the two covalent Si targets (Ar$\to$Si, continuous film $h_{a,\mathrm{eq}} = 36.2 \pm 0.5\;\Ang$ with $\max A_{\mathrm{am}} = 1.00$: $0.095 \pm 0.016 \to 0.062 \pm 0.009\;\Ang$; He$\to$Si, dispersed-pocket equivalent thickness $h_{a,\mathrm{eq}} = 32.7 \pm 1.6\;\Ang$ with $\max A_{\mathrm{am}} = 0.72$: $0.042 \pm 0.008 \to 0.020 \pm 0.009\;\Ang$), whereas the three crystalline metals yield identical phase-gated Newtonian and corotational Jeffreys $R_q$ ($0.129 \pm 0.050$, $0.101 \pm 0.025$, and $0.066 \pm 0.017\;\Ang$ for Cu, Fe, and W; $\tau_{\mathrm{rms}} \equiv 0$) once spurious Window~I viscoelastic flow is gated off.

\begin{figure}[!htbp]
  \centering
  \includegraphics[width=0.92\textwidth]{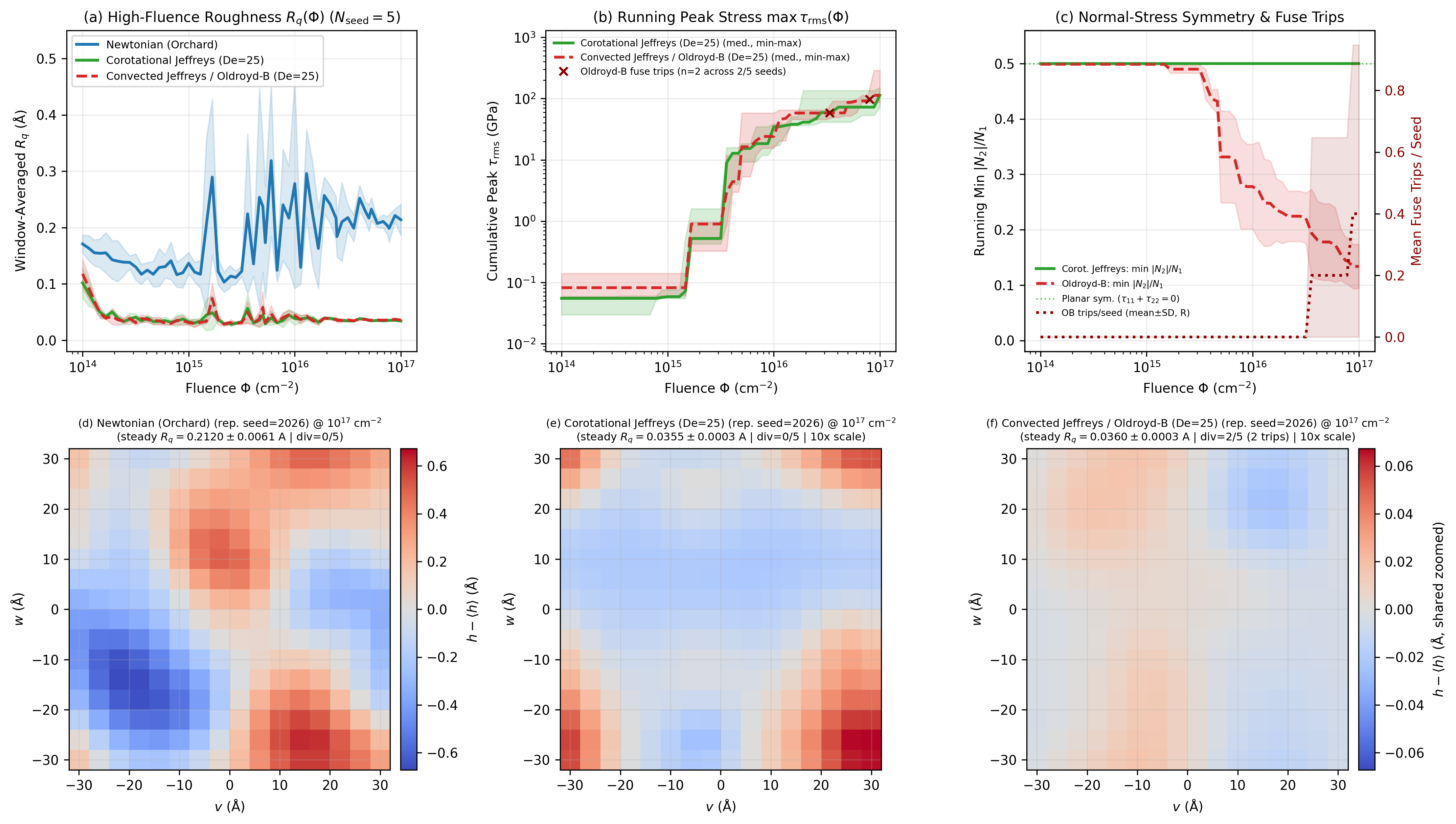}
  \caption{Five-seed high-fluence micro-patch evolution for 2.0~keV Ar$\to$Si ($6.4 \times 6.4\;\mathrm{nm}^2$, $65^\circ$, 300~K, $De = 25$, $N = 40,960$, $\Phi = 1.00 \times 10^{17}\;\mathrm{cm}^{-2}$): (a)~local window-averaged roughness $R_q(\Phi)$ (mean $\pm 1\;\mathrm{SD}$), (b)~running peak stress $\max\,\tau_{\mathrm{rms}}(\Phi)$ (median and min--max band) with $\times$ markers denoting Oldroyd-B fuse-trip fluences ($n = 2$ across 2/5 seeds; tripped/reset steps are excluded from $\tau_{\mathrm{rms}}$, and fuse-trip counts / $\min\lvert N_2 \rvert / N_1$ record the failure), (c)~running minimum $\lvert N_2 \rvert / N_1$ (left axis, dotted line marks planar symmetry $\tau_{11} + \tau_{22} = 0$) and mean cumulative Oldroyd-B fuse trips per seed (mean $\pm 1\;\mathrm{SD}$, right axis), and (d--f)~representative (seed~2026) two-dimensional height maps at $1.00 \times 10^{17}\;\mathrm{cm}^{-2}$ annotated with 5-seed local steady-state $R_q$ and divergence counts (panels~(e,~f) share a single $10\times$ magnified viscoelastic color scale on the right to resolve fine surface relief).}
  \label{fig:micropatch}
\end{figure}

To probe deep sputter recession, amorphous-layer saturation, and long-term constitutive stability within a local micro-patch, Fig.~\ref{fig:micropatch} extends the $6.4 \times 6.4\;\mathrm{nm}^2$ ($64 \times 64\;\Ang^2$) 2.0~keV Ar$\to$Si benchmark ($65^\circ$, $De = 25$) an additional order of magnitude to $\Phi = 1.00 \times 10^{17}\;\mathrm{cm}^{-2}$ ($N = 40,960$, $N_{\mathrm{seed}} = 5$). Because this periodic domain is 3--6 times smaller than typical 20--40~nm experimental ripple wavelengths under 0.25--2.0~keV Ar$\to$Si irradiation, this test characterizes local micro-patch steady states and constitutive divergence boundaries rather than broad-beam experimental ripple selection or full-wavelength nonlinear saturation. After $\sim 39\;\mathrm{nm}$ of sputter recession ($\langle u \rangle = 386.5\text{--}388.6 \pm 0.4\text{--}2.3\;\Ang$, steady sputter yield $Y = 1.944\text{--}1.951 \pm 0.002\text{--}0.008$---falling squarely within the $1.5\text{--}2.5$ atoms/ion literature band near the $60^\circ\text{--}65^\circ$ oblique yield peak for 2.0~keV Ar$\to$Si, combining SDTrimSP benchmarks~\cite{Mutzke2019} with oblique-incidence angular yield scaling~\cite{Yamamura1984}---and saturated amorphous thickness $h_a = 75.9\text{--}77.9 \pm 1.2\text{--}2.3\;\Ang$), seed-to-seed scatter in the local time-averaged roughness ($\Phi \in [5 \times 10^{16}, 1 \times 10^{17}]\;\mathrm{cm}^{-2}$) narrows sharply: Newtonian evolution settles at $0.2120 \pm 0.0061\;\Ang$ (coefficient of variation 2.9\%), whereas corotational Jeffreys suppresses steady roughness 6.0-fold to $0.0355 \pm 0.0003\;\Ang$ (coefficient of variation 0.8\%; Oldroyd-B yields $0.0360 \pm 0.0003\;\Ang$). Extending the fluence from $10^{16}$ to $10^{17}\;\mathrm{cm}^{-2}$ drives the pre-blowup symmetry breaking of Fig.~\ref{fig:constitutive}b into overt extensional failure: starting around $\Phi \sim 3\text{--}5 \times 10^{15}\;\mathrm{cm}^{-2}$ (Fig.~\ref{fig:micropatch}c), Oldroyd-B departs monotonically from the $\lvert N_2 \rvert / N_1 = 0.5$ planar-symmetry line in all 5/5 seeds (reaching a running minimum of $0.134 \pm 0.040$, range $0.077\text{--}0.185$) and trips the extensional divergence fuse in 2/5 seeds at $3.38 \times 10^{16}$ and $8.01 \times 10^{16}\;\mathrm{cm}^{-2}$ (2 total trips across 5 seeds; Fig.~\ref{fig:micropatch}b). Its surface roughness ($0.0360 \pm 0.0003\;\Ang$) stays finite because the fuse resets tripped cells to zero stress prior to RMS logging. Trajectory-averaged stresses remain comparable across both viscoelastic branches ($0.0489 \pm 0.0032$ vs.\ $0.0617 \pm 0.0026\;\mathrm{GPa}$), while post-fuse running peak RMS stress (excluding tripped/reset steps) shows a median of $113.4\;\mathrm{GPa}$ (range $72.3\text{--}149.9\;\mathrm{GPa}$, mean $111.5 \pm 32.4\;\mathrm{GPa}$) for corotational Jeffreys versus $112.8\;\mathrm{GPa}$ (range $86.7\text{--}288.4\;\mathrm{GPa}$, mean $138.6 \pm 84.7\;\mathrm{GPa}$) for Oldroyd-B. Rare $\mathcal{O}(10^2\;\mathrm{GPa})$ transient elastic peaks in corotational Jeffreys during extreme sub-picosecond cascades reflect mathematical boundedness of the Jaumann closure at high $Wi$ (0/5 fuse trips across all 204,800 cascades, exact $\lvert N_2 \rvert / N_1 = 0.499998 \pm 1 \times 10^{-10}$) rather than an attainable elastic ceiling for real a-Si, which would yield plastically well below such stresses.

\FloatBarrier
\subsection{Meso-Scale Domain Extension (\texorpdfstring{$40 \times 40\;\mathrm{nm}^2$}{40x40 nm2}) and Grid-Resolution Convergence (\texorpdfstring{$32\times 32$ vs.\ $64\times 64$}{32x32 vs. 64x64})}

\begin{figure}[!htbp]
  \centering
  \includegraphics[width=0.92\textwidth]{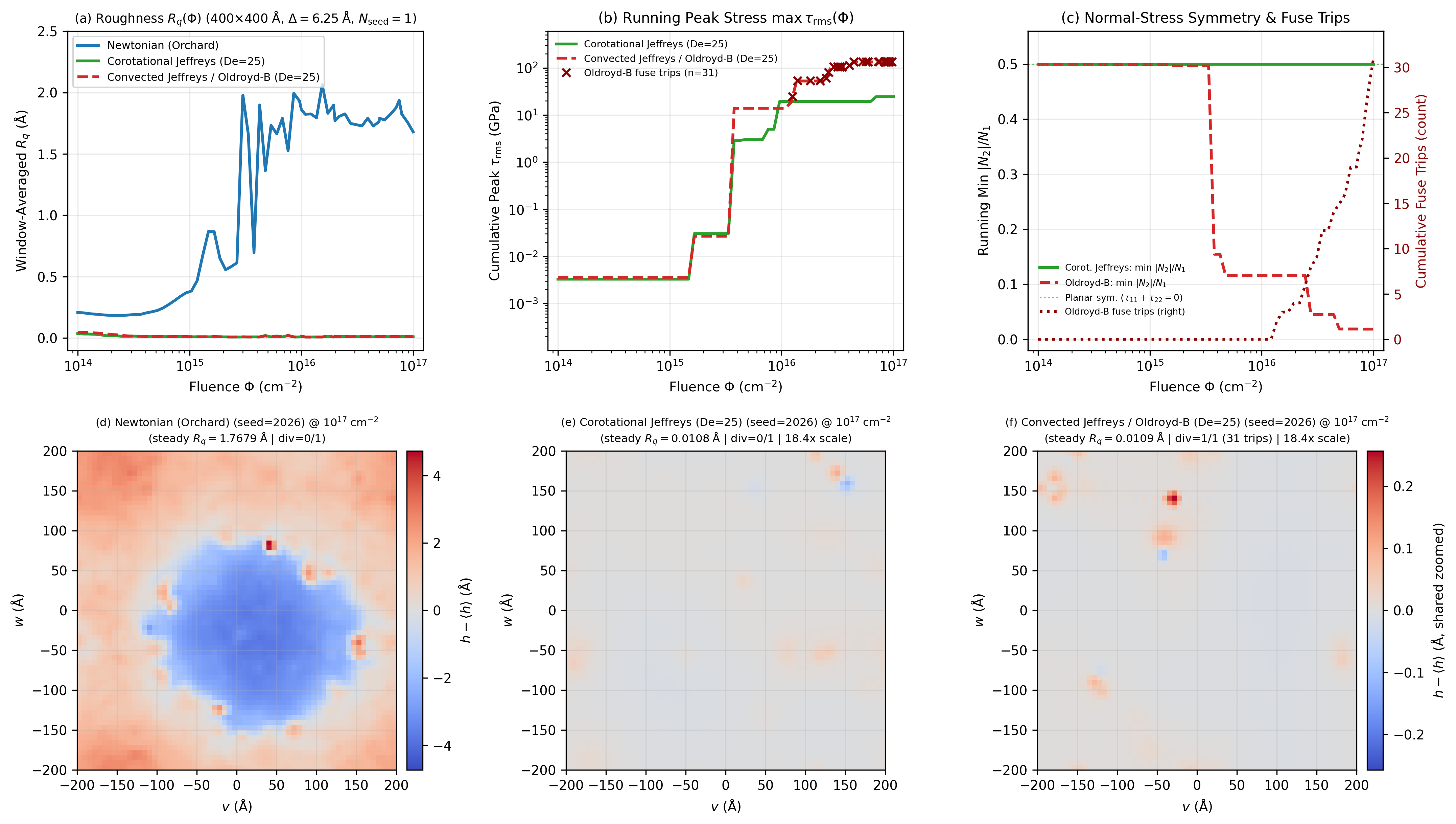}
  \caption{Meso-scale high-fluence evolution on a $40 \times 40\;\mathrm{nm}^2$ ($400 \times 400\;\Ang^2$) domain using the refined $64\times 64$ grid ($\Delta = 6.25\;\Ang$, $N = 1,600,000$, $\Phi = 1.00 \times 10^{17}\;\mathrm{cm}^{-2}$, axes unified with the $32\times 32$ companion Fig.~\ref{fig:s2}). (a)~Window-averaged $R_q(\Phi)$, (b)~running peak stress $\max\,\tau_{\mathrm{rms}}(\Phi)$ with $\times$ markers denoting Oldroyd-B fuse-trip fluences ($n = 31$; tripped/reset steps are excluded from $\tau_{\mathrm{rms}}$, and fuse-trip counts / $\min\lvert N_2 \rvert / N_1$ record the failure), (c)~running minimum $\lvert N_2 \rvert / N_1$ and cumulative fuse trips, and (d--f)~end-state 2D height fields (panels~(e,~f) share a single $18.4\times$ magnified viscoelastic color scale on the right).}
  \label{fig:mesoscale}
\end{figure}

To test whether the micro-patch behavior persists when the lateral domain expands into the experimental 20--40~nm ripple-wavelength regime, Fig.~\ref{fig:mesoscale} extends the 2.0~keV Ar$\to$Si benchmark ($65^\circ$, 300~K, $De = 25$, $\dot{\Phi} = 10^{15}\;\mathrm{cm}^{-2}\mathrm{s}^{-1}$, single stochastic realization, seed~2026) to a $40 \times 40\;\mathrm{nm}^2$ ($400 \times 400\;\Ang^2$) periodic surface up to $\Phi = 1.00 \times 10^{17}\;\mathrm{cm}^{-2}$ ($N = 1.60 \times 10^6$ ions) across two lateral FFT grid resolutions: a coarse $32\times 32$ mesh ($\Delta = 12.5\;\Ang$, shown in companion Fig.~\ref{fig:s2}) and a refined $64\times 64$ mesh ($\Delta = 6.25\;\Ang$). Every run passes host mass conservation with surface volume balance error $\le 7.21 \times 10^{-5}\;\Ang^3$.

\begin{table}[!htbp]
  \centering
  \caption{Comparison between $32\times 32$ ($\Delta = 12.5\;\Ang$) and $64\times 64$ ($\Delta = 6.25\;\Ang$) grids at $40 \times 40\;\mathrm{nm}^2$, $\Phi = 1.00 \times 10^{17}\;\mathrm{cm}^{-2}$ (single stochastic realization, seed~2026). Steady $R_q$ reports the single-trajectory temporal mean $\pm$ temporal SD over $\Phi \ge 5\times 10^{16}\;\mathrm{cm}^{-2}$ (strongly right-skewed under localized transient craters in the viscoelastic branches, rather than a multi-seed ensemble SD); Peak $\tau_{\mathrm{rms}}$, Max $Wi$, Fuse Trips, and Global Min $\lvert N_2 \rvert / N_1$ are exact per-ion accumulated extrema/counts across all $1.60\times 10^6$ ions (emitted every 10 ions; excluding fuse-reset steps from Peak $\tau_{\mathrm{rms}}$ and Max $Wi$).}
  \label{tab:mesoscale}
  \scriptsize
  \setlength{\tabcolsep}{3.2pt}
  \resizebox{\textwidth}{!}{%
  \begin{tabular}{@{}llrrrrrrrr@{}}
    \toprule
    Grid & Closure & $\langle u \rangle$ ($\Ang$) & Steady $R_q$ ($\Ang$) & End $R_q / R_z$ ($\Ang$) & $Y / R_N$ & $h_a$ ($\Ang$) & Peak $\tau_{\mathrm{rms}}$ (GPa) & Max $Wi$ / Trips & Min $\lvert N_2 \rvert / N_1$ \\
    \midrule
    $32\times 32$ (12.5~\Ang) & Newtonian & 390.10 & $1.7673 \pm 0.3565$ & 1.4355 / 6.1803 & 1.956 / 0.1500 & 75.07 & 0.00 & 0.00 / 0 & --- \\
    $32\times 32$ (12.5~\Ang) & Corotational Jeffreys & 387.13 & $0.0099 \pm 0.0260$ & 0.0085 / 0.0996 & 1.949 / 0.1482 & 77.90 & 0.156 & 0.285 / 0 & 0.499998 \\
    $32\times 32$ (12.5~\Ang) & Convected Jeffreys / OB & 387.63 & $0.0101 \pm 0.0274$ & 0.0086 / 0.0975 & 1.952 / 0.1481 & 78.05 & 0.252 & 0.906 / 0 & 0.472819 \\
    \midrule
    $64\times 64$ (6.25~\Ang) & Newtonian & 389.50 & $1.7679 \pm 0.3297$ & 1.8053 / 8.5019 & 1.953 / 0.1503 & 75.07 & 0.00 & 0.00 / 0 & --- \\
    $64\times 64$ (6.25~\Ang) & Corotational Jeffreys & 386.71 & $0.0108 \pm 0.0286$ & 0.0070 / 0.2147 & 1.945 / 0.1483 & 76.64 & 24.56 & 127.95 / 0 & 0.499998 \\
    $64\times 64$ (6.25~\Ang) & Convected Jeffreys / OB & 386.96 & $0.0109 \pm 0.0316$ & 0.0123 / 0.3439 & 1.947 / 0.1487 & 77.77 & 133.99 & 73.34 / 31 & 0.018421 \\
    \bottomrule
  \end{tabular}%
  }
\end{table}

Comparison across Table~\ref{tab:mesoscale} reveals two clear trends: (1)~\textbf{Macroscopic sputter dynamics and Newtonian roughness are already grid-converged at $32\times 32$}---between $32\times 32$ and $64\times 64$, sputter recession $\langle u \rangle$, steady sputter yield $Y$, and reflection $R_N$ vary by $< 0.5\%$, saturated amorphous thickness $h_a$ varies by $< 1.7\%$ ($75.07\text{--}78.05$ vs.\ $75.07\text{--}77.77\;\Ang$), and Newtonian steady-state roughness $R_q$ varies by $0.03\%$ ($1.7673$ vs.\ $1.7679\;\Ang$). In the two viscoelastic branches, steady $R_q$ shifts by only $0.0008\text{--}0.0009\;\Ang$ in absolute terms ($\sim 8\%\text{--}9\%$ relative, from $0.0099\text{--}0.0101\;\Ang$ to $0.0108\text{--}0.0109\;\Ang$), reflecting slightly sharper resolution of localized crater rims while preserving the $162\text{--}179\times$ suppression relative to Newtonian evolution ($164\text{--}179\times$ for corotational Jeffreys). Notably, this also explains the opposite domain-size scaling of steady $R_q$ between the $6.4 \times 6.4\;\mathrm{nm}^2$ micro-patch (Fig.~\ref{fig:micropatch}) and the $40 \times 40\;\mathrm{nm}^2$ domain (Fig.~\ref{fig:mesoscale}): Newtonian evolution is governed by long-wavelength Bradley--Harper instability---here developing a single fundamental 2D pit/mound mode at the 40~nm ripple-wavelength scale (Fig.~\ref{fig:mesoscale}d)---and therefore grows with lateral domain width ($0.2120 \to 1.7679\;\Ang$, $\sim 8.3\times$), whereas once corotational Jeffreys memory suppresses long-wavelength instability, the residual $R_q$ reduces to localized transient single-impact crater noise of fixed spatial extent ($\sim \sigma$) that is diluted by the flat background across the $39\times$ larger domain area ($0.0355 \to 0.0108\;\Ang$). (2)~\textbf{Local viscoelastic strain rates and Oldroyd-B singularity detection require $\Delta \lesssim 6.25\;\Ang$ ($\sim 1.56\sigma$, with Gaussian sputter kernel $\sigma = 4.0\;\Ang$)}: on the coarse $12.5\;\Ang$ grid, cell averaging smooths viscoelastic near-crater slopes ($\max\lvert\nabla h\rvert = 0.42\text{--}0.44$, versus $0.63$ for Newtonian; $\max Wi = 0.29\text{--}0.91 < 1$), suppressing peak stresses to $0.16\text{--}0.25\;\mathrm{GPa}$ with 0 fuse trips and only mild symmetry drift ($\lvert N_2 \rvert / N_1 = 0.473$), thereby masking Oldroyd-B's extensional singularity. Refining to $64\times 64$ captures steep local viscoelastic slopes ($\max\lvert\nabla h\rvert = 1.07\text{--}1.19$, versus $1.36$ for Newtonian; $\max Wi = 73.34\text{--}127.95$), unambiguously separating corotational Jeffreys (bounded peak stress $24.56\;\mathrm{GPa}$, 0 fuse trips, exact $\lvert N_2 \rvert / N_1 = 0.499998$) from Oldroyd-B (31 fuse trips starting at $1.255 \times 10^{16}\;\mathrm{cm}^{-2}$, post-fuse peak stress $133.99\;\mathrm{GPa}$, and collapse of $\lvert N_2 \rvert / N_1$ to $0.0184$). This same grid-spacing sensitivity ($\Delta = 6.25\;\Ang$ here versus $\Delta = 4.0\;\Ang$ on the $16\times 16$, $6.4\;\mathrm{nm}$ micro-patch), combined with reduced area dilution of localized single-crater stress spikes in the domain-RMS metric ($\propto 1/\sqrt{A}$), also explains why the micro-patch resolves sharper local gradients and higher transient elastic peaks ($72.3\text{--}149.9\;\mathrm{GPa}$ in Fig.~\ref{fig:micropatch} vs.\ $24.56\;\mathrm{GPa}$ in Fig.~\ref{fig:mesoscale}).

Reconciling the near-complete ripple suppression at $De = 25$ ($R_q \approx 0.011\;\Ang$) with experimental 20--40~nm ripple formation under 300~K Ar$\to$Si irradiation (1.0~keV in~\cite{Madi2011} and extended 0.25--2.0~keV trends reviewed in~\cite{MunozGarcia2014,Norris2019}) clarifies the physical role of the effective Deborah number. Because inter-cascade intervals satisfy $\Delta t_{\mathrm{flux}} \gg \lambda_1$, short-time elastic rebound attenuates the net ballistic curvature forcing by an effective retention factor $\alpha(De) < 1$ (from Section~2.2 in the short-time zero-capillary limit, $\alpha(De) \approx (1 + \beta De)/(1 + De)$, yielding $\alpha \approx 0.135$ at $\beta = 0.10, De = 25$) while long-time capillary leveling proceeds at $\eta_{\mathrm{rad}}$, producing an effective linear growth rate $\sigma_{\mathrm{eff}}(k) = \alpha(De)\,\lvert\nu_{\mathrm{BH}}\rvert k^2 - \omega_{\mathrm{Orch}}(k)$ (where $\lvert\nu_{\mathrm{BH}}\rvert > 0$ is the destabilizing Bradley--Harper curvature coefficient). At $De = 25$, $\alpha(De) \ll 1$ shifts the unstable cutoff wavelength beyond the 40~nm domain and quenches ripple amplification. Experimental ripple growth therefore implies either that transient liquid-like thermal-spike cores reach viscosities substantially below the $1.0\;\mathrm{Pa\cdot s}$ baseline---placing the effective cascade Deborah number in the viscous-to-crossover regime ($De \lesssim 1$, where Fig.~\ref{fig:deborah} shows minimal elastic suppression)---or that extreme local stresses relax via irreversible plastic rearrangements (e.g., shear transformation zones) rather than remaining purely elastic. Accordingly, the $De = 25$ high-fluence benchmark should be viewed as a strongly elastic, high-$Wi$ upper bound designed to stress-test constitutive boundedness rather than a direct parameter fit to room-temperature a-Si ripple amplitudes.

\section{Scope Limitations and Conclusions}

\noindent\textbf{Limitations.} Although the high-fluence benchmark extends up to $40 \times 40\;\mathrm{nm}^2$ ($1.60 \times 10^6$ ions at $\Phi = 1.00 \times 10^{17}\;\mathrm{cm}^{-2}$, resolving the 20--40~nm ripple band and verifying $64\times 64$ gradient convergence), the $40\;\mathrm{nm}$ periodic boundary still accommodates only a single fundamental 2D mode at the 40~nm ripple-wavelength scale (and only a single random seed at this scale), leaving multi-wavelength parallel ripple selection, coarsening, and nonlinear saturation on broad domains ($L \gtrsim 100\;\mathrm{nm}$) to future work. In addition, the real-space polymeric stress update employs a two-dimensional planar membrane reduction ($\tau_{33} = 0$) driven by surface-slope kinematic proxies rather than a full three-dimensional Stokes bulk velocity solve; all simulations were conducted at 300~K without elevated-temperature dynamic recrystallization or ion-species-specific room-temperature dynamic annealing (so low-fluence light-ion He$\to$Si equivalent amorphous thicknesses $h_{a,\mathrm{eq}}$ integrate dispersed pockets rather than representing a continuous amorphous layer); the continuum He--cavity equation of state in c-Si adopts the macroscopic van Wieringen--Warmoltz solution enthalpy $H_S = 0.48\;\mathrm{eV}$~\cite{VanWieringen1956} without explicitly separating the Pauli repulsion of neutral monovacancies from barrierless divacancy ($V_2$) trapping predicted by \emph{ab initio} calculations~\cite{Estreicher1997} (inert at 300~K where interstitial He diffusion is frozen, but requiring explicit defect-speciation refinement at elevated annealing temperatures); and both $\eta_{\mathrm{spike}}$ and $D_{\mathrm{th}}$ use effective material constants pending temperature-dependent calibration via nonequilibrium molecular dynamics.

\medskip
\noindent\textbf{Conclusions.} Coupling event-driven BCA cascades to a two-window $(t_{\mathrm{bal}}, t_{\mathrm{spike}})$ temporal envelope and a corotational Jeffreys surface closure bridges ballistic momentum deposition with diffusive and viscoelastic continuum transport within a single conserved framework (1,421 primary benchmarks plus 480 phase-gating ablation runs; 1,901/1,901 cumulative runs conserved). Multi-seed ensemble statistics confirm that neglecting near-surface diffusion and outgassing causes pure BCA to overestimate 0.1--2.0~keV He retention on Cu, Fe, and W by 7--60 percentage points while missing the mass-dependent displacement-threshold separation between Cu/Fe and W---and that phase-gating viscoelastic surface rheology to amorphous layers prevents spurious GPa-scale Window~I stress spikes on crystalline metals without perturbing gas retention---whereas viscoelastic memory in low-energy Ar$\to$Si reliably suppresses surface roughening above $De \approx 1$ independently of pulse-envelope shape. Extending oblique 2.0~keV Ar$\to$Si irradiation across $\Phi = 1.00 \times 10^{16}\text{--}1.00 \times 10^{17}\;\mathrm{cm}^{-2}$ on both $6.4 \times 6.4\;\mathrm{nm}^2$ micro-patches and $40 \times 40\;\mathrm{nm}^2$ meso-scale domains establishes a clear stability contrast: Oldroyd-B breaks planar extension--shear symmetry in all 10/10 seeds by $10^{16}\;\mathrm{cm}^{-2}$ ($\min\lvert N_2 \rvert / N_1 = 0.293 \pm 0.061$) and trips the extensional divergence fuse by $10^{17}\;\mathrm{cm}^{-2}$ in 2/5 micro-patch seeds (at $3.38\text{--}8.01 \times 10^{16}\;\mathrm{cm}^{-2}$) and 31 times on the refined $40 \times 40\;\mathrm{nm}^2$ $64\times 64$ grid (while being masked at 0 trips on the coarse $32\times 32$ mesh), whereas corotational Jeffreys remains bounded across all cascades with zero fuse trips and exact planar symmetry ($\lvert N_2 \rvert / N_1 = 0.499998$) while recovering the Orchard Newtonian limit as $De \to 0$.

\medskip
\noindent\textbf{Code and Data Availability.} The C++20/OpenMP CLI source code, regression test suite, benchmark runner scripts, aggregated multi-seed and high-fluence CSV datasets, representative end-state 2D height fields, and publication figures are openly available under the Apache-2.0 license on GitHub at \url{https://github.com/Babooninboots/MultiscaleBCA} (release \texttt{v1.1.1}) and permanently archived on Zenodo at \href{https://doi.org/10.5281/zenodo.25780252}{doi:10.5281/zenodo.25780252} (concept DOI for all versions: \href{https://doi.org/10.5281/zenodo.25303711}{doi:10.5281/zenodo.25303711}).

\clearpage
\section*{Supplementary Material}
\addcontentsline{toc}{section}{Supplementary Material}
\setcounter{figure}{0}
\renewcommand{\thefigure}{S\arabic{figure}}

\begin{figure}[!htbp]
  \centering
  \includegraphics[width=0.90\textwidth]{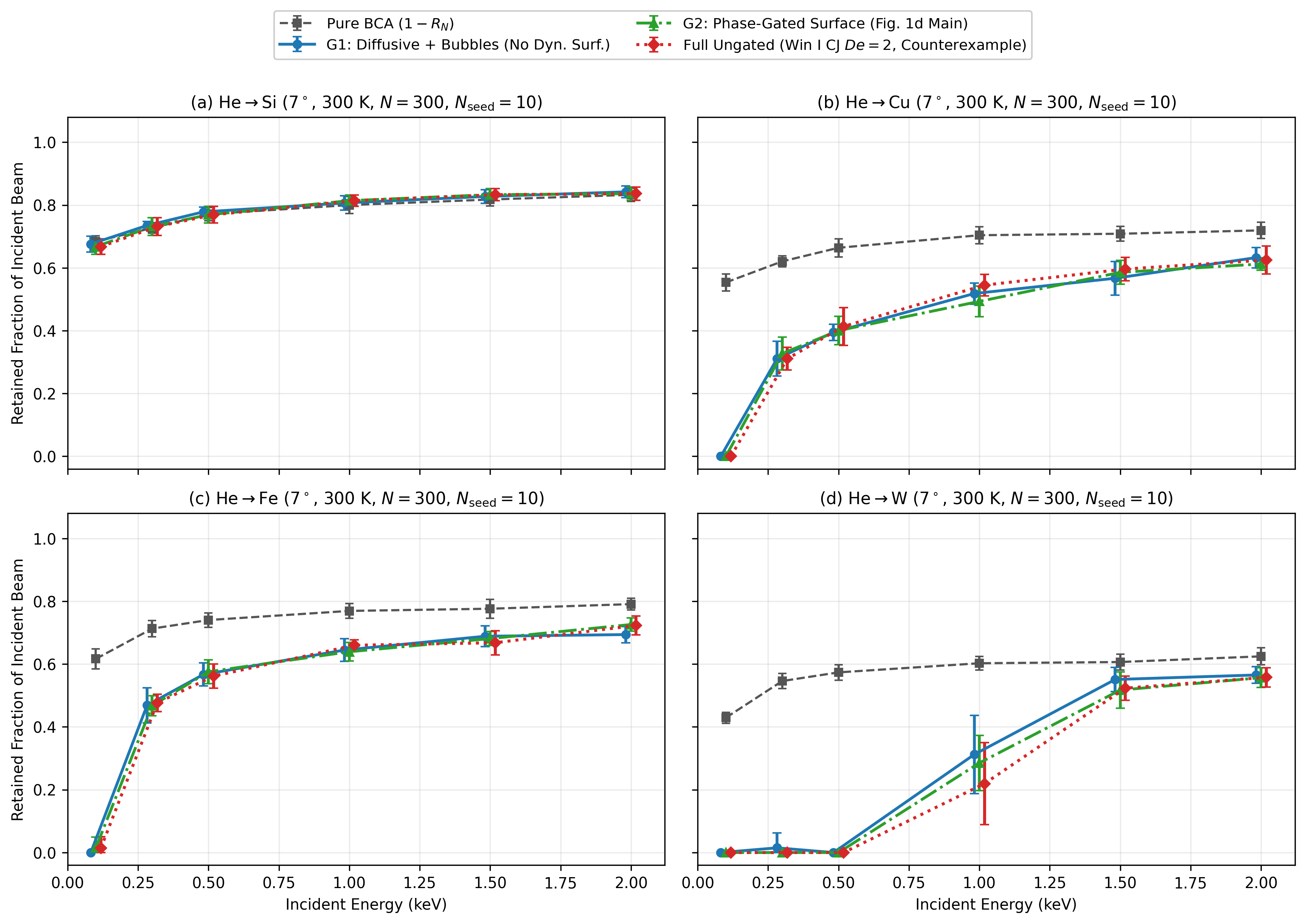}
  \caption{Ten-seed surface-rheology and phase-gating ablation across all four low-energy He targets---Si, Cu, Fe, and W (0.1--2.0~keV, $7^\circ$, 300~K, $\dot{\Phi} = 10^{16}\;\mathrm{cm}^{-2}\mathrm{s}^{-1}$, $N = 300$, $\Phi = 7.32 \times 10^{14}\;\mathrm{cm}^{-2}$; error bars denote $\pm 1\;\mathrm{SD}$, clipped at zero for non-negative retention)---comparing the pure-BCA ballistic implantation ceiling ($1 - R_N$), diffusive/bubble-only evolution without a dynamic surface (G1, \texttt{-{}-no-dynamic-surface}), phase-gated surface evolution (G2, \texttt{-{}-visc-amorph-only}, disabling Window~I/II viscoelasticity on crystalline metals), and ungated Window~I corotational Jeffreys rheology at $De = 2$ (Full Ungated). Across all 24 target--energy combinations (720 conserved coupled runs), G1, G2, and Full Ungated collapse onto a single retention curve within sampling uncertainty (note: the small G1 bar at 0.3~keV He$\to$W reflects a single-seed rare He self-trapping trap-mutation fluctuation, $\mathrm{TM} = 1$), confirming that light-gas retention is decoupled from surface viscoelastic leveling, while phase-gating (G2) prevents the spurious GPa-scale Window~I stresses and artificial roughness damping triggered by shallow bubble-burst pinholes on crystalline metals (Fig.~\ref{fig:ablation}c inset).}
  \label{fig:s1}
\end{figure}

\begin{figure}[!htbp]
  \centering
  \includegraphics[width=0.92\textwidth]{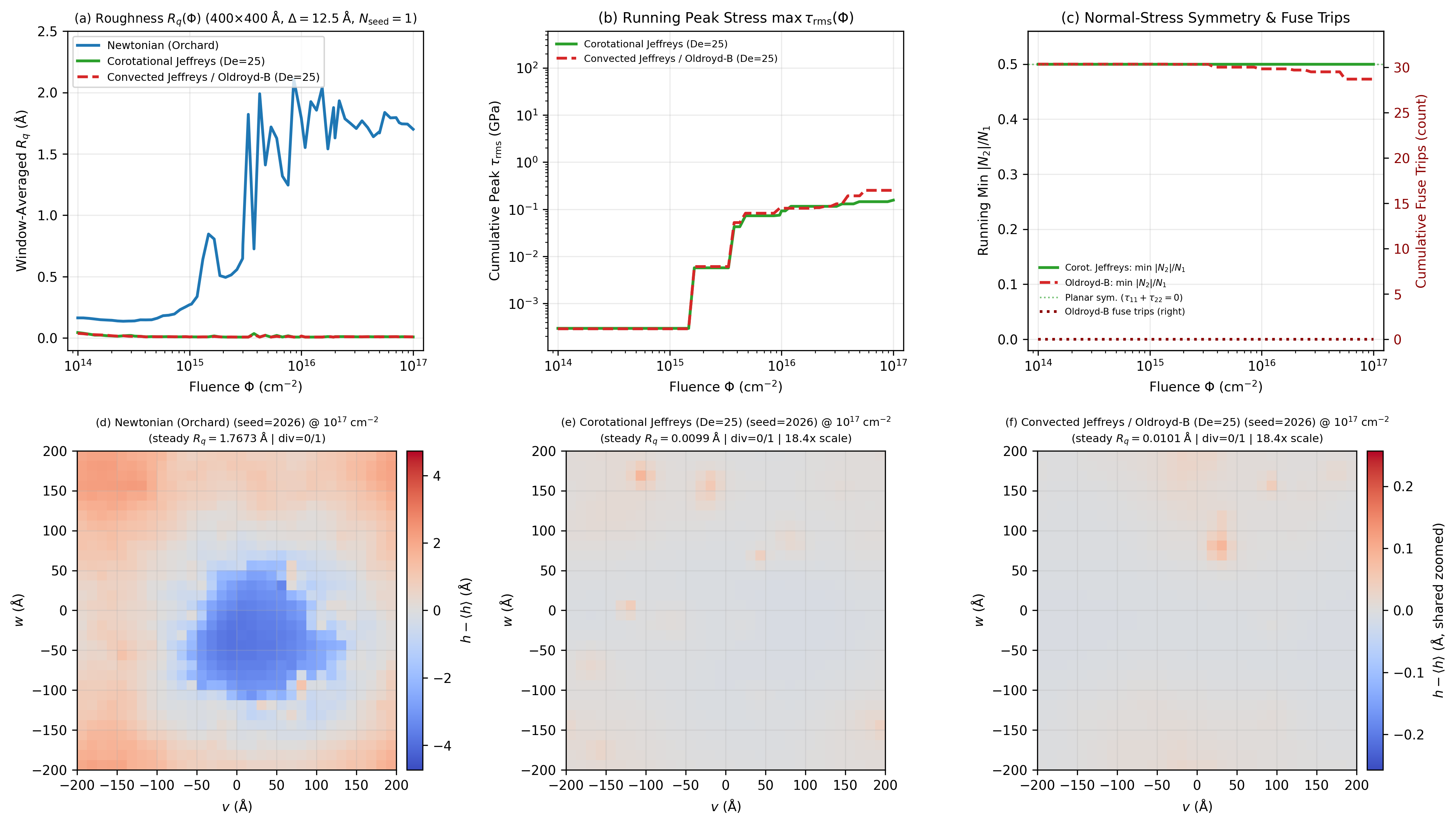}
  \caption{Companion coarse-grid meso-scale evolution for 2.0~keV Ar$\to$Si ($40 \times 40\;\mathrm{nm}^2$, $400 \times 400\;\Ang^2$, $65^\circ$, 300~K, $De = 25$, $\dot{\Phi} = 10^{15}\;\mathrm{cm}^{-2}\mathrm{s}^{-1}$, $N = 1,600,000$ ions, $\Phi = 1.00 \times 10^{17}\;\mathrm{cm}^{-2}$, single stochastic realization, seed~2026) on a $32\times 32$ lateral FFT grid ($\Delta = 12.5\;\Ang$), plotted with axes and color scales unified with the refined $64\times 64$ ($\Delta = 6.25\;\Ang$) benchmark in Fig.~\ref{fig:mesoscale}. (a)~Window-averaged roughness $R_q(\Phi)$, (b)~running peak transient stress $\max\,\tau_{\mathrm{rms}}(\Phi)$ (zero fuse trips on this coarse mesh), (c)~running minimum $\lvert N_2 \rvert / N_1$ (left axis) and cumulative Oldroyd-B fuse trips (right axis, identically zero here), and (d--f)~end-state 2D height fields (panels~(e,~f) share the $18.4\times$ zoomed viscoelastic color scale on the right). While macroscopic sputter recession, sputter yield, amorphous-layer thickness, and Newtonian roughness are already converged at $32\times 32$ (Table~\ref{tab:mesoscale}), coarse cell averaging ($\Delta = 12.5\;\Ang \approx 3.1\sigma$) smooths local viscoelastic crater-wall slopes ($\max\lvert\nabla h\rvert = 0.42\text{--}0.44$, $\max Wi = 0.29\text{--}0.91 < 1$), masking the high-$Wi$ Oldroyd-B extensional divergence (0 trips, mild $\lvert N_2 \rvert / N_1 = 0.473$ drift) that erupts unambiguously on the refined $64\times 64$ grid ($\Delta = 6.25\;\Ang \approx 1.56\sigma$, 31 fuse trips and $\lvert N_2 \rvert / N_1 \to 0.0184$ in Fig.~\ref{fig:mesoscale}).}
  \label{fig:s2}
\end{figure}

\noindent This Supplementary Material provides the two companion figures referenced in the main text: (i)~the complete four-target phase-gating and surface-rheology ablation across 0.1--2.0~keV He$\to$Si, Cu, Fe, and W (Fig.~\ref{fig:s1}, expanding Fig.~\ref{fig:ablation}c), and (ii)~the coarse-grid ($32\times 32$, $\Delta = 12.5\;\Ang$) meso-scale high-fluence benchmark (Fig.~\ref{fig:s2}, axes unified with Fig.~\ref{fig:mesoscale}).

\end{document}